\documentclass[aps,prx,twocolumn,superscriptaddress,longbibliography,floatfix]{revtex4-2}
\usepackage{amsmath,amssymb,bm,graphicx,xcolor,mathtools}
\usepackage[colorlinks=true,linkcolor=blue,citecolor=blue,urlcolor=blue]{hyperref}
\graphicspath{{../}}
\newcommand{\ks}{\tilde{\bm{k}}}
\newcommand{\bp}{\bm{p}}
\newcommand{\bq}{\bm{q}}
\newcommand{\br}{\bm{r}}
\newcommand{\bk}{\bm{k}}
\newcommand{\Itot}{I_{\mathrm{tot}}}

\begin{document}
\raggedbottom
\title{Lifshitz shifting in the chirality-resolved phason spectra \\ 
of a helical valence-bond phase}

\author{Zhi-Yao Ning}
\email{zyning39@gmail.com}
\affiliation{Institute of Solid-State Physics, University of Tokyo, Tokyo, 277-0882, Japan}

\author{Jun Takahashi}
\email{juntakahashi@issp.u-tokyo.ac.jp}
\affiliation{Institute of Solid-State Physics, University of Tokyo, Tokyo, 277-0882, Japan}

\author{Naoki Kawashima}
\email{kawashima@issp.u-tokyo.ac.jp}
\affiliation{Institute of Solid-State Physics, University of Tokyo, Tokyo, 277-0882, Japan}
\affiliation{Trans-scale Quantum Science Institute, The University of Tokyo, Tokyo 113-0033, Japan}

\date{\today}
\begin{abstract}
Dynamical excitation spectra probe collective modes and connect microscopic models to spectroscopic experiments. 
In a helical valence-bond phase, low-energy collective motion occurs in the bond-singlet order parameter and therefore requires probes sensitive to scalar bond correlations.  
Here we study the chiral phason excitation using an effective valence-bond field theory together with stochastic series expansion and stochastic analytic continuation, establishing how microscopic singlet operators couple to the phase fluctuations of the singlet helix.
In particular, linear combinations of singlet operators separate the low-energy phase response into conjugate chirality-resolved phason branches, whose momenta are shifted by a Lifshitz invariant in proportion to their phase charge $\ell$ under uniform shifts of the helix phase. Specifically, we observe a charge-one fundamental branch around $X$ and $Y$, a doubly shifted second harmonic near $\Gamma$, and an unshifted phase-neutral gradient branch near $M$. 
Our numerical scaling supports massless phason propagation across all phase charges, while uniform phase sliding at the shifted ordering wave vectors is captured by a quantum-rotor model by a single fitting parameter. 
Beyond this microscopic realization, our operator-resolved framework applies generally to modulated singlet order and provides concrete selection rules for experimental spectroscopies and quantum-geometric probes of helical quantum matter.
\end{abstract}
\maketitle
\section{Introduction}
Dynamical structure factors (DSFs) directly reveal the collective excitations beyond static ground-state order of correlated quantum matter, providing a direct link between microscopic theory and inelastic scattering experiments~\cite{VanHove1954,Lovesey1984,DevereauxHackl2007,Ament2011RIXS,ZhitomirskyChernyshev2013,Mitrano2024RIXS}. For example, in ordered magnets, inelastic neutron scattering maps magnon dispersions across the Brillouin zone~\cite{Brockhouse1957,HalperinHohenberg1969,Squires2012Scattering}, while polarization analysis resolves the handedness of spin precession by selecting incoming and outgoing neutron-spin channels~\cite{Blume1963,Maleyev1963,Moon1969,Maleyev2002,Nambu2020MagnonPolarization}. In particular, when spins collectively form a spatial helix, phase fluctuations along the helix axis propagate as helimagnons~\cite{Belitz2006helimagnon,Garst2017}, whose folded branches and mode locking have been observed in chiral magnets by neutron and resonant x-ray scattering~\cite{Janoschek2010,Kugler2015,Weber2018FieldDependence,Chen2026HelimagnetModeLocking}. 
Similar collective modes occur outside magnetism as well, where polarization-resolved Raman and resonant inelastic x-ray scattering (RIXS) select incident and scattered photon polarizations to distinguish chiral phonons in nonmagnetic crystals~\cite{Ishito2023ChiralPhononRaman,Ueda2023ChiralPhononRIXS}, whereas incommensurate density waves support a sliding phason that shifts the modulation phase at fixed amplitude~\cite{CurratJanssen1988,LeeRiceAnderson1974,Gruner1988,GaoKhalaf2022Phasons,Kim2023MassivePhason}. However, a very different situation arises if a helical modulation forms purely on the spin-singlet bonds of an $\mathrm{SU}(2)$-invariant magnet. Since such a state carries no ordered local moment, standard dipole spin probes do not couple directly to its phase fluctuations. It is then natural to ask which microscopic operators can access this sliding mode and separate opposite chiralities of singlet dynamics.

To understand how singlet bonds alone can support collective phason excitations, quantum dimer models provide an instructive setting where dynamics emerges purely from constrained bond degrees of freedom~\cite{RokhsarKivelson1988,MoessnerRaman2011Dimers}. 
On the square lattice, the hard-core dimer constraint maps onto a lattice $\mathrm{U}(1)$ gauge theory whose dual height field gives a quadratically dispersing Rokhsar--Kivelson photon~\cite{Henley2004,Ardonne2004,Fradkin2004,Vishwanath2004}. In that description, different lattice dimer operators sample height gradients and periodic vertex fields at distinct momenta~\cite{Lauchli2008,Fradkin2004}. 
Away from the Rokhsar--Kivelson point,
weak columnar locking opens a pseudo-Goldstone gap accompanied by a finite-volume rotor tower~\cite{Banerjee2014,Banerjee2016}. When an incommensurate tilt removes this locking, however, uniform shifts can slide the bond pattern freely~\cite{Fradkin2004,Vishwanath2004}, much as in gapless floating phases of constrained chains and Rydberg atom arrays~\cite{ChepigaMila2019Floating,Zhang2025FloatingRydberg}.

In microscopic 
spin-$1/2$ Hamiltonians, by contrast, numerical spectroscopy near valence-bond solid (VBS) phases has focused mostly on $S=1$ spin excitations. Typical examples include 2-spinon continua near $(\pi,0)$ at deconfined critical points~\cite{Shao2017PRX,Ma2018DQCP,HalimehPunk2016Chiral} and longitudinal Higgs modes~\cite{Podolsky2011,Lohofer2015Bilayer,Qin2017,Zhou2021PRL}, whereas dynamical dimer correlations have only recently gained attention as direct probes of $S=0$ excitations invisible to spin scattering~\cite{Drescher2026TriangularDimer}. 
As the collective singlet fluctuation governs the low-energy dynamics of the VBS order, 
it could be directly detected by the singlet excitation spectroscopy. 
More specifically, a square-lattice columnar VBS is characterized by a complex order parameter built from horizontal and vertical dimerization~\cite{ReadSachdev1989,ReadSachdev1990,Senthil2004Science,Sandvik2007JQ,LouSandvik2009b}. Rotating its phase converts bond orientations at fixed amplitude~\cite{TakahashiSandvik2020}. When fourfold anisotropy weakens, this angular motion softens~\cite{Lou2007U1,Shao2016Science} and appears as a transverse bond mode in the so-called $J$--$Q_3$ model~\cite{Liu2026spectra}. Recent proposals for chiral VBS states have relied on Dzyaloshinskii--Moriya interactions, which break the $\mathrm{SU}(2)$ symmetry and make chiral triplon splittings visible in spin correlations~\cite{KoyamaHattori2026}. 
On the other hand, there exist nonmagnetic helical phases that leave the spin-rotation and time-reversal symmetries intact, thereby prohibiting the spin structure factor from directly probing the $S=0$ phase modes. 
A spectroscopic diagnosis that isolates such conjugate phason branches microscopically has remained unclear.

In this work, we address this question in the sign-problem-free staircase $J$--$Q_3$ model~\cite{Zhao2020HVB,LiuLouChen2026tilted}, where a staggered exchange modulation induces a Lifshitz invariant and stabilizes a helical valence-bond (HVB) phase over a wide parameter range. Using an effective valence-bond field theory together with stochastic series expansion (SSE) quantum Monte Carlo and stochastic analytic continuation (SAC)~\cite{Sandvik1999SSE,Sandvik1998SAC,ShaoSandvik2023}, we establish how distinct microscopic bond operators couple to the excitations of the singlet helix (Secs.~\ref{sec:model} and~\ref{sec:spectra}). To organize these responses, we classify bond operators by how they transform under a uniform shift of a HVB phase: an operator component that acquires a factor $e^{i\ell\alpha}$ under a phase shift $\alpha$ carries phase charge $\ell$. In particular, combining horizontal and vertical bond-singlet probes with relative phases $\pm\pi/2$ reverses their cross-correlation interference without breaking spin-rotation or time-reversal symmetry. Analogous to circular polarization analysis in scattering experiments, this construction resolves bond-order chirality in the singlet sector and separates opposite bright $|\ell|=1$ phason branches shifted from the columnar wave vectors in proportion to the real-space winding. Along the diagonal Brillouin-zone path, the same phase field produces both a charge-two ($|\ell|=2$) second spatial harmonic near $\Gamma$, whose conjugate phason branches are separated by combining nearest-neighbor and diagonal bond projectors, and an unshifted phase-neutral ($\ell=0$) gradient branch at $M$ fixed by an exact Hamiltonian source identity. Finite-size scaling supports a massless phason prediction on the accessible energy and length scales, whereas slow imaginary-time relaxation right at the shifted ordering wave vectors follows a compact quantum-rotor tower~\cite{Anderson1952,NeubergerZiman1989,Bernu1992,Roscilde2023Rotor,YangSengupta2026Supersolid} controlled by a single parameter (rotor inertia) across both phase charges (Sec.~\ref{sec:comparison}). Finally, we compare scalar bond-singlet, diagonal-dimer, and spin spectra in Sec.~\ref{sec:channels} to show how spin rank, bond geometry, and momentum path jointly determine mode visibility, and we discuss implications for scattering experiments and quantum-geometric probes in Sec.~\ref{sec:disc}.

\section{Model and effective theory}
\label{sec:model}
Here we organize our theoretical description of the HVB phase from microscopic bond operators to collective singlet dynamics. Starting from the staircase $J$--$Q_3$ Hamiltonian, we first coarse-grain the spin-singlet bond projectors into a complex valence-bond order parameter (Sec.~\ref{sec:micro}). 
Within the low-energy phason dynamics, 
the uniform coordinate-sliding degree of freedom quantizes to a compact quantum rotor, whereas the spatially varying fluctuations form propagating phasons on top of it. 
Based on this decomposition, we map microscopic bond operators onto distinct phase-charge channels and construct chirality-resolved and phase-neutral probes in Sec.~\ref{sec:vertices}. Finally, to extend the phason dispersion across complete Brillouin-zone paths, we formulate a minimal nearest-cell lattice rotor model (Sec.~\ref{sec:kernel}).

\subsection{\texorpdfstring{Staircase $J$--$Q_3$ model and bond-singlet field}{Staircase J-Q3 model and bond-singlet field}}
\label{sec:micro}
\begin{figure}[tbp]
\includegraphics[width=\columnwidth]{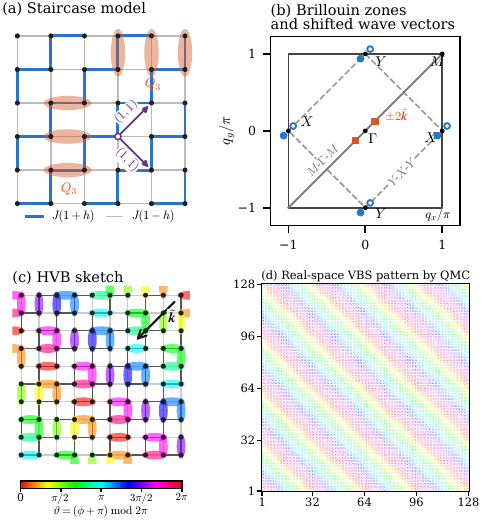}
\caption{Model, ordering wave vectors, and real-space bond order. (a) Staircase exchange with strong $J(1+h)$ and weak $J(1-h)$ bonds; three parallel projector ellipses represent a $Q_3$ interaction. Arrows indicate the primitive translations $(1,1)$ and $(1,\bar1)$ of the two-site unit cell. (b) Brillouin zones, measured cuts, and illustrative shifted wave vectors (filled/open blue circles: fundamental $X/Y\pm\ks$ for $\psi_+/\psi_-$; orange squares: second harmonic $\Gamma\pm2\ks$). (c) Schematic helical modulation of the local columnar orientation with a shortened period. Panels (c,d) share the hue coordinate $\vartheta=(\phi+\pi)\bmod 2\pi$, where $\phi$ is the local bond-order phase. (d) Discrete-bond visualization at $g=0.32,h=1,L=128$, obtained from bond expectation values averaged over a finite Monte Carlo window. Hue denotes the local bond-order phase and opacity denotes bond amplitude, following the convention of Ref.~\cite{Ning2026SpinonComplexes}.}
\label{fig:model}
\end{figure}
We study the staircase $J$--$Q_3$ model~\cite{Zhao2020HVB,LiuLouChen2026tilted}:
\begin{equation}
H=-\sum_b J_b P_b-Q\sum_{c}P_{c_1}P_{c_2}P_{c_3},\qquad P_{ij}=\tfrac14-\bm S_i\cdot\bm S_j ,
\label{eq:H}
\end{equation}
on $L\times L$ square lattices with $V=L^2$ sites, where $b$ runs over nearest-neighbor bonds and $c$ over columns and rows of three parallel bonds. The nearest-neighbor exchange follows a diagonal staircase modulation [Fig.~\ref{fig:model}(a)]:
\begin{equation}
J_x(\br)=J\,[1+h(-1)^{x+y}],\quad J_y(\br)=J\,[1-h(-1)^{x+y}].
\label{eq:stair}
\end{equation}
For $h\ne0$, this alternating exchange enlarges the unit cell to two sites with primitive translations $(1,1)$ and $(1,\bar1)$, making $M=(\pi,\pi)$ a reciprocal-lattice vector of the modulated crystal. Throughout, energies are measured in units of $J+Q=1$ and parameterized by the coupling ratio $g=J/(J+Q)$. 
On a finite lattice, periodic boundaries quantize the helical wave vector to $\ks \coloneqq 2\pi\bm w/L$ with integer winding $\bm w\in\mathbb Z^2$ (specifically diagonal sectors $\bm w=(-w,-w)$ with $w>0$ here). As a result, finite-size quantization generally holds $\ks$ slightly away from the optimal bulk wave vector $\bm k_0$ that minimizes the thermodynamic free-energy density.

To probe the valence-bond (VB) dynamics within the $\mathrm{SU}(2)$-scalar singlet sector, we measure the bond-singlet projectors $P_\alpha(\br)$ ($\alpha=x,y$ for horizontal and vertical bonds anchored at their left or bottom site $\br$) and their Fourier modes $d_\alpha(\bq)=V^{-1/2}\sum_{\br}e^{-i\bq\cdot\br}P_\alpha(\br)$. Because horizontal and vertical columnar dimerizations condense at $X=(\pi,0)$ and $Y=(0,\pi)$, respectively~\cite{Lou2007U1,Zhao2020HVB}, stripping off these staggered sign factors and coarse-graining defines two orthogonal real coordinates $(\mathcal V_x,\mathcal V_y)$ of local columnar bond order: $\mathcal V_x\sim[(-1)^xP_x]_{\rm coarse}$ and $\mathcal V_y\sim[(-1)^yP_y]_{\rm coarse}$. Combining them into the complex valence-bond order parameter
\begin{equation}
    \Psi(\br)=\mathcal V_x(\br)+i\mathcal V_y(\br)\sim(-1)^xP_x+i(-1)^yP_y
    \label{eq:psidef}
\end{equation}
maps the planar bond-orientation angle onto the phase of $\Psi$. In the helical phase, this bond-order vector rotates uniformly along $\ks$ as $\Psi(\br)\simeq\rho_0 e^{i(\ks\cdot\br+\phi_0)}$ [Fig.~\ref{fig:model}(c,d)], advancing linearly along the helix axis while remaining uniform in the transverse direction.

\subsection{Effective field theory, phason and rotor}
\label{sec:eft}
The staircase exchange modulation breaks the translation symmetry on the uniform square lattice, while the remaining glide reflection allows a Lifshitz term. 
Keeping the lowest symmetry-allowed derivatives~\cite{ChaikinLubensky,Fradkin2013FieldTheories}, a minimal Euclidean action for the singlet order parameter at low energies and long wavelengths is
\begin{align}
S_E=\int d\tau\,d^2r\,\bigg[
&\frac{\kappa_\tau}{2}|\partial_\tau\Psi|^2+U(|\Psi|^2)
+\frac{a_\parallel}{2}|\partial_\parallel\Psi|^2 \nonumber\\
&+\frac{a_\perp}{2}|\partial_\perp\Psi|^2
+\lambda_L\operatorname{Im}(\Psi^*\partial_\parallel\Psi)
+\varepsilon_{\rm lock}\bigg],
\label{eq:SE}
\end{align}
where $a_\parallel$ and $a_\perp$ are the spatial stiffnesses along the longitudinal and transverse axes $\hat e_\parallel=(1,1)/\sqrt2$ and $\hat e_\perp=(1,-1)/\sqrt2$, and $\varepsilon_{\rm lock}$ accounts for lattice locking. The Lifshitz invariant favors a spatial twist of the bond-order orientation, playing a role analogous to Dzyaloshinskii--Moriya interaction in chiral magnets~\cite{Dzyaloshinskii1964Helix,ChaikinLubensky}. In polar coordinates $\Psi=\rho e^{i\theta}$, this term becomes $\lambda_L\rho^2\partial_\parallel\theta$, and completing the square in the longitudinal phase gradient gives
\begin{equation}
\frac{a_\parallel\rho^2}{2}
(\partial_\parallel\theta-k_{0\parallel})^2
-\frac{\lambda_L^2\rho^2}{2a_\parallel},
\qquad k_{0\parallel}=-\frac{\lambda_L}{a_\parallel}.
\label{eq:lifshitz-square}
\end{equation}
This fixes the preferred helical wave number $k_{0\parallel}$ and deepens the effective radial potential to $U_{\mathrm{eff}}(\rho)=U(\rho^2)-\lambda_L^2\rho^2/(2a_\parallel)$, whose minimum selects the equilibrium amplitude $\rho_0$ and whose curvature sets the Gaussian amplitude gap $\Delta_\eta^2=U_{\mathrm{eff}}''(\rho_0)/\kappa_\tau$ (see Appendix~\ref{app:theory} for the strain correction when finite-size quantization enforces $\ks\ne\bm k_0$).

Expanding about the selected helical state,
\begin{equation}
\Psi(\br,\tau)=[\rho_0+\eta(\br,\tau)]
e^{i[\ks\cdot\br+\phi_0(\tau)+\tilde\phi(\br,\tau)]},
\label{eq:param}
\end{equation}
separates radial amplitude fluctuations $\eta$ from angular phase fluctuations. Physically, a uniform shift $\phi_0(\tau)$ rigidly slides the entire helix without altering its wave vector ($\partial_\parallel\phi_0=0$), whereas spatially varying fluctuations $\tilde\phi(\br,\tau)$ ($\int d^2r\,\tilde\phi=0$ within each fixed winding sector) locally stretch or compress the winding pattern. Below the amplitude gap, integrating out $\eta$ renormalizes the effective temporal susceptibility $\chi_\phi\approx\kappa_\tau\rho_0^2$ and spatial stiffnesses $K_i\approx a_i\rho_0^2$ at the optimal wave vector. When lattice locking is negligible ($\varepsilon_{\rm lock}=0$), the cross term vanishes because $\int d^2r\,\partial_\parallel\tilde\phi=0$ in any fixed winding sector. The low-energy phase action then decouples into uniform and propagating parts,
\begin{equation}
S_\phi=S_0+S_{\tilde\phi},
\label{eq:Sphi}
\end{equation}
with
\begin{equation}
S_0=\frac{\Itot}{2}\int_0^\beta d\tau\,(\partial_\tau\phi_0)^2,
\qquad \Itot=V\chi_\phi,
\label{eq:zero-mode}
\end{equation}
and
\begin{equation}
S_{\tilde\phi}=\frac12\int d\tau\,d^2r\,
\big[\chi_\phi(\partial_\tau\tilde\phi)^2
+K_\parallel(\partial_\parallel\tilde\phi)^2 +K_\perp(\partial_\perp\tilde\phi)^2\big].
\label{eq:phaseaction}
\end{equation}
Here $I_{\rm tot}$ is the rotor inertia. Because the uniform angle $\phi_0\equiv\phi_0+2\pi$ is compact, it cannot be linearized as an unbounded harmonic oscillator on a finite torus. Instead, it quantizes as a planar quantum rotor~\cite{Anderson1952,NeubergerZiman1989,HasenfratzNiedermayer1993,Roscilde2023Rotor},
\begin{equation}
H_{\rm rot}=\frac{\hat m^2}{2\Itot},\,\,
\hat m=-i\partial_{\phi_0},\,\, E_m=\frac{m^2}{2\Itot},\,\,m\in\mathbb Z,
\label{eq:rotor-H}
\end{equation}
where $m$ counts integer quanta of internal bond-phase angular momentum. In the unlocked low-energy theory ($\varepsilon_{\rm lock}=0$), operator components are classified by their phase charge $\ell$ under the emergent sliding symmetry $\phi_0\to\phi_0+\alpha$: $\Psi$, $\Psi^2$, and $\partial_\parallel\tilde\phi$ carry $\ell=1,2,0$, respectively (with opposite signs for their conjugates). This transformation label is distinct from both total spin $S$ and electric charge, and becomes an approximate quantum number if weak lattice pinning is present. In the angular-momentum basis $\langle\phi_0|m\rangle=e^{im\phi_0}/\sqrt{2\pi}$, an operator carrying phase charge $\ell$ changes the rotor angular momentum from $m$ to $m+\ell$ ($e^{i\ell\phi_0}|m\rangle=|m+\ell\rangle$), yielding the normalized thermal rotor correlator at inverse temperature $\beta=1/T$:
\begin{equation}
C_\ell(\tau)=
\frac{\sum_m e^{-[(\beta-\tau)m^2+\tau(m+\ell)^2]/(2\Itot)}}
{\sum_m e^{-\beta m^2/(2\Itot)}}.
\label{eq:rotor}
\end{equation}
This slow zero-mode dynamics dominates the imaginary-time decay right at the shifted wave vectors $\bq_c$, whose momentum offsets are set by the helical plane-wave factors $e^{\pm i\ell\ks\cdot\br}$. We compare this rotor form with Monte Carlo data in Sec.~\ref{sec:rotortests} (see Appendix~\ref{app:theory} for its dual winding representation and Appendix~\ref{app:fits} for the fitting protocol).

Simultaneously, the nonuniform field $\tilde\phi$ supports linearly dispersing phasons,
\begin{equation}
E_\phi(\bp)=\sqrt{c_\parallel^2p_\parallel^2+c_\perp^2p_\perp^2},
\qquad c_i^2=K_i/\chi_\phi .
\label{eq:dispersion}
\end{equation}
In our low-energy theory we assume the lattice locking term $\varepsilon_{\rm lock}$ is negligible, so that the phason is massless. In principle, lattice commensurability can still induce a small pinning gap, analogous to the pseudo-Goldstone mode of a weakly locked columnar VBS~\cite{Banerjee2016} driven by monopoles in the dual height description~\cite{Vishwanath2004,TongGaugeTheory}. Numerical finite-size scaling of the lowest finite-momentum phason mode up to $L=128$ (Fig.~\ref{fig:phasonfss}) supports this assumption within the accessible energy and length scales.

\subsection{Connecting bond probes to the fluctuations}
\label{sec:vertices}
While the effective action describes the collective phase field, microscopic bond operators determine which phase-charge sectors and momenta each probe accesses. Subleading amplitude and multiparticle terms also contribute whenever allowed by symmetry (Appendix~\ref{app:theory}). Near the columnar wave vectors $X$ and $Y$, the probes $d_x(X+\bk)$ and $d_y(Y+\bk)$ measure the two real VB components at a common residual momentum $\bk$. Expanding Eq.~\eqref{eq:param},
\[
\Psi=e^{i(\ks\cdot\br+\phi_0)}
[\rho_0+\eta+i\rho_0\tilde\phi+\cdots],
\]
shows that any single real bond operator couples equally to the conjugate fields $\Psi$ and $\Psi^*$. Linearly combining them with relative phases $\pm i$ defines the circular probes
\begin{equation}
\psi_\pm(\bk)=
\frac{1}{\sqrt2}\left(d_x(X+\bk)\pm i d_y(Y+\bk)\right),
\label{eq:circular-def}
\end{equation}
which couple at leading order to $\Psi$ and $\Psi^*$, respectively. Under a uniform phase shift $\phi_0\to\phi_0+\alpha$, $\psi_\pm$ acquire opposite phase factors $e^{\pm i\alpha}$. Analogous to circular polarization in scattering, they resolve opposite bond-order chiralities inside the $(\mathcal V_x,\mathcal V_y)$ plane without breaking spin-rotation or time-reversal symmetries. Because the conjugate helical plane-wave factors $e^{\pm i\ks\cdot\br}$ shift the wave vector oppositely, $\psi_\pm$ selectively isolate the phason branch at $\bp=\bk\mp\ks$.

Near $\Gamma$, quadratic composites of the columnar order parameter become directly accessible through single-bond operators. Squaring the staggered bond variables cancels their rapid oscillations ($2X$ and $2Y$ are reciprocal-lattice vectors), while spin-$1/2$ projector idempotency ($P_\alpha^2=P_\alpha$) reduces their sum and difference to $[(-1)^xP_x]^2\pm[(-1)^yP_y]^2=P_x\pm P_y$. In the continuum limit, these combinations are respectively even and odd under exchanging bond orientations and match $|\Psi|^2=\mathcal V_x^2+\mathcal V_y^2$ and $\operatorname{Re}\Psi^2=\mathcal V_x^2-\mathcal V_y^2$ (Appendix~\ref{app:harmonicmatching}). This directly suggests constructing the real symmetric and antisymmetric bond combinations at a shared lattice momentum $\bq$,
\begin{equation}
u(\bq)=\frac{d_x(\bq)+d_y(\bq)}{\sqrt2},
\qquad
v(\bq)=\frac{d_x(\bq)-d_y(\bq)}{\sqrt2}.
\label{eq:uv-def}
\end{equation}

\begin{table*}[tbp!]
\caption{Leading bond-probe correspondence across phase charges $\ell$ (where an operator component transforms by $e^{i\ell\alpha}$ under a uniform phase shift $\phi_0\to\phi_0+\alpha$; note $C_0(\tau)=1$). Here $\bk$ denotes residual momentum measured from $X/Y$ for $d_{x/y},\psi_\pm$, whereas $\bq$ denotes full lattice momentum for $u,v,K_\pm$. Subleading amplitude and multiparticle continua enter wherever symmetry permits (Appendix~\ref{app:theory}).}
\label{tab:dict}
\begin{ruledtabular}
\begin{tabular}{p{1.1cm}p{3.4cm}p{2.9cm}p{1.4cm}p{7.4cm}}
Probe & Momentum & Leading field & Rotor & Leading collective response\\
\hline
$d_{x/y}$ & $\bk=\pm\ks+\bp$ & $\operatorname{Re}\Psi,\operatorname{Im}\Psi$ & $C_1$ & Charge-one fundamental phason pair\\
$\psi_\pm$ & $\bk=\pm\ks+\bp$ & $\Psi,\Psi^*$ & $C_1$ & Chirality-resolved charge-one phason branch\\
$v$ & $\bq=\Gamma\pm2\ks+\bp$ & $\operatorname{Re}\Psi^2$ & $C_2$ & Charge-two second-harmonic phason pair\\
$K_\pm$ & $\bq=\Gamma\pm2\ks+\bp$ & $\Psi^2,(\Psi^*)^2$ & $C_2$ & Chirality-resolved second-harmonic phason branch\\
$u$ & $\bq=\Gamma+\bp$ & $|\Psi|^2$, gradient & $C_0$ & Neutral amplitude band and derivative continua\\
$v$ & $\bq=M+\bp$ & $\partial_\parallel\tilde\phi$ & $C_0$ & Unshifted neutral phase-gradient phason branch\\
\end{tabular}
\end{ruledtabular}
\end{table*}

The phase-neutral combination $|\Psi|^2=\rho_0^2+2\rho_0\eta+\cdots$ couples $u$ directly to radial amplitude fluctuations, analogous to the scalar susceptibility of a two-component order parameter~\cite{Podolsky2011,PodolskySachdev2012,RoseDupuis2018Momentum}. By contrast, $\operatorname{Re}\Psi^2=\rho^2\cos2\theta$ depends explicitly on the angle $\theta$ and therefore couples $v$ to phase fluctuations as well. Setting $\Theta=\ks\cdot\br+\phi_0$,
\begingroup
\setlength{\abovedisplayskip}{7pt}
\setlength{\belowdisplayskip}{7pt}
\setlength{\abovedisplayshortskip}{7pt}
\setlength{\belowdisplayshortskip}{7pt}
\begin{equation}
\begin{aligned}
\operatorname{Re}\Psi^2
={}&(\rho_0^2+2\rho_0\eta)\cos2\Theta\\
&-2\rho_0^2\tilde\phi\sin2\Theta+\cdots .
\end{aligned}
\end{equation}
\endgroup
The linear term couples to a single phason around the second-harmonic wave vectors $\pm2\ks$. It represents a second spatial harmonic of the same collective phason rather than an independent mode or a two-phason pair, carrying phase charge $|\ell|=2$ and relaxing via $C_2(\tau)$ under uniform sliding.

Near $M=(\pi,\pi)$, the same antisymmetric operator $v$ acquires a phase-neutral physical meaning. Differentiating the Hamiltonian Eq.~\eqref{eq:H} with respect to the staircase modulation strength $h$ gives the exact source identity
\begin{equation}
-\partial_h H=J\sum_{\br}(-1)^{x+y}
[P_x(\br)-P_y(\br)]=J\sqrt{2V}\,v(M).
\label{eq:Oh}
\end{equation}
Because tuning $h$ shifts the preferred wave number $k_{0\parallel}$, the operator conjugate to $h$ couples directly to the longitudinal phase gradient $\partial_\parallel\tilde\phi$, which is the local density of helical winding. Consequently, $v(M+\bp)$ couples to an unshifted phason branch emerging directly from $M$ with zero phase charge and no rotor factor.

Separating the conjugate second-harmonic phason branches near $\Gamma$ requires pairing the bond-imbalance cosine wave $N_c$ ($\operatorname{Re}\Psi^2$) with its sine partner $N_s$ ($\operatorname{Im}\Psi^2$). Squaring Eq.~\eqref{eq:psidef} on the lattice gives $\Psi^2=P_x-P_y+i(-1)^{x+y}\{P_x,P_y\}\equiv N_c+iN_s$. Because orthogonal bond projectors sharing a site do not commute, their anticommutator $\{P_x,P_y\}$ naturally induces singlet correlations across the plaquette corner, generating the diagonal next-nearest-neighbor projector $P_d(\br)=\tfrac14-\bm S_{\br+\hat x}\cdot\bm S_{\br+\hat y}$:
\begin{equation}
N_c=P_x-P_y,\qquad
N_s=\frac{(-1)^{x+y}}2(P_x+P_y-P_d).
\label{eq:harmonic-micro}
\end{equation}
In momentum space, $N_c(\bq)=d_x(\bq)-d_y(\bq)=\sqrt2\,v(\bq)$. Along $\bq=(q,q)$, we project $N_s(\bq)$ onto the odd sector under twofold rotation about an $x$-bond center. This removes both the even $P_x+P_y$ term and residual cosine mixing, leaving the pure $\sin2\theta$ component $N_s^{\rm o}(\bq)=-\tfrac12 e^{-iq/2}\cos(q/2)\,d_d(\bq+M)$, where $d_d$ is the Fourier mode of $P_d$ (Appendix~\ref{app:harmonicmatching}). Since $N_c\simeq Z_c\operatorname{Re}\Psi^2$ and $N_s^{\rm o}\simeq Z_o\operatorname{Im}\Psi^2$ enter with distinct coarse-graining prefactors, rescaling by $r=Z_o/Z_c$ (determined from the correlator ratio at the second-harmonic wave vector; Appendix~\ref{app:harmonicdata}) defines the chirality-resolved second-harmonic probes
\begin{equation}
K_\pm(\bq)=\frac{N_c(\bq)\pm i\,N_s^{\rm o}(\bq)/r}{\sqrt2},
\label{eq:harmonic-circular}
\end{equation}
whose continuum limits $(Z_c/\sqrt2)\,\rho^2e^{\pm2i\theta}$ select $\Psi^2$ and $(\Psi^*)^2$ to isolate single phasons at $\bp=\bq\mp2\ks$ near $\Gamma$ inside the spin-singlet sector (Sec.~\ref{sec:mgm}). Table~\ref{tab:dict} summarizes this operator--field dictionary across all phase charges (details in Appendix~\ref{app:theory}).

\subsection{Lattice dispersion relations}
\label{sec:kernel}
To extend the linear continuum dispersion Eq.~\eqref{eq:dispersion} across complete Brillouin-zone paths, we formulate a minimal effective lattice rotor model retaining only nearest-cell couplings on the two-site staircase unit cells $\bm R$ with primitive vectors $\bm a_1=(1,1)$ and $\bm a_2=(1,-1)$~\cite{Kogut1979,Doniach1981,Bak1982,Sachdev2011,Fradkin2013FieldTheories,AltlandSimons2023},
\begin{equation}
H_{\rm rot}=\frac U2\sum_{\bm R}n_{\bm R}^2
-\sum_{\bm R,\mu}J_\mu^{\rm rot}
\cos(\theta_{\bm R+\bm a_\mu}-\theta_{\bm R}-A_\mu),
\label{eq:cell-rotor}
\end{equation}
where $n_{\bm R}$ is conjugate to $\theta_{\bm R}$, and $J_\mu^{\rm rot}$ and $U$ are effective cell parameters. $A_\mu=\bm k_0\cdot\bm a_\mu$ ($\mu=1,2$) is a static bond phase offset encoding the Lifshitz invariant of Eqs.~\eqref{eq:SE}--\eqref{eq:lifshitz-square} on the lattice, specifically $A_1=\sqrt2\,k_{0\parallel}=-\sqrt2\,\lambda_L/a_\parallel$ along $\bm a_1$ and $A_2=0$ along $\bm a_2$. Minimizing the cosine coupling selects the classical helical saddle $\theta_{\bm R}=\bm k_0\cdot\bm R+\phi_0$ in the bulk, whereas periodic boundaries on a finite torus quantize the realized winding to $\ks$ with a small residual strain (Appendix~\ref{app:theory}). Matching the long-wavelength velocities then gives a single periodic phason dispersion centered at zero fluctuation momentum $\bp=0$,
\begin{equation}
E_{\rm lat}^2(\bp)=
2c_\parallel^2\sin^2\frac{p_x+p_y}{2}
+2c_\perp^2\sin^2\frac{p_x-p_y}{2}.
\label{eq:Elat}
\end{equation}
Along the diagonal cut $\bp=(p_d,p_d)$, the positive branch simplifies to $\sqrt2c_\parallel|\sin p_d|$. Unlike the long-wavelength velocities $c_i$ and the momentum shifts, the high-momentum shape of Eq.~\eqref{eq:Elat} is not uniquely determined by the continuum theory, since longer-range cell couplings or mixing with higher-energy continua can deform the dispersion away from $\bp=0$. Comparing Eq.~\eqref{eq:Elat} with the numerical spectra therefore examines how short-ranged the effective phase stiffness is and how well the phason remains separated from higher-energy continua. Meanwhile, the Lifshitz shifts seen in the dynamical spectra come from taking the Fourier transform of a charge-$\ell$ bond probe ($\propto e^{i\ell\theta_{\bm R}}$) on top of the helical background $e^{i\ell\ks\cdot\bm R}$ selected by $A_\mu$.
Substituting the corresponding residual momentum $\bp=\bq-\bm Q-\ell\ks$ ($\bp=\bk\mp\ks$ for the fundamental branches, $\bp=\bq-(\Gamma\pm2\ks)$ for the second harmonics and $\bp=\bq-M$ for the neutral response) then maps a single phase dispersion onto the shifted wave vectors $\bq_c=\bm Q+\ell\ks$ across momentum space.

By contrast, for the gapped amplitude response, we adopt a phenomenological guide along the diagonal,
\begin{equation}
E_{\rm ref}(t)=\sqrt{\Delta_{\rm ref}^2+
A_{\rm ref}^2\sin^2(\pi t)},\qquad \bq/\pi=(t,t),
\label{eq:amplitude}
\end{equation}
to parameterize the lower contour of the high-energy $u$ band in Sec.~\ref{sec:mgm}. The phason velocity is extracted directly from finite-momentum imaginary-time correlators (Sec.~\ref{sec:xy}), while the $u$-band edge parameters and fitting conventions are collected in Appendix~\ref{app:fits}.

\section{Numerical bond-singlet spectroscopy}\label{sec:spectra}
\begin{figure*}[t]
\includegraphics[width=\textwidth]{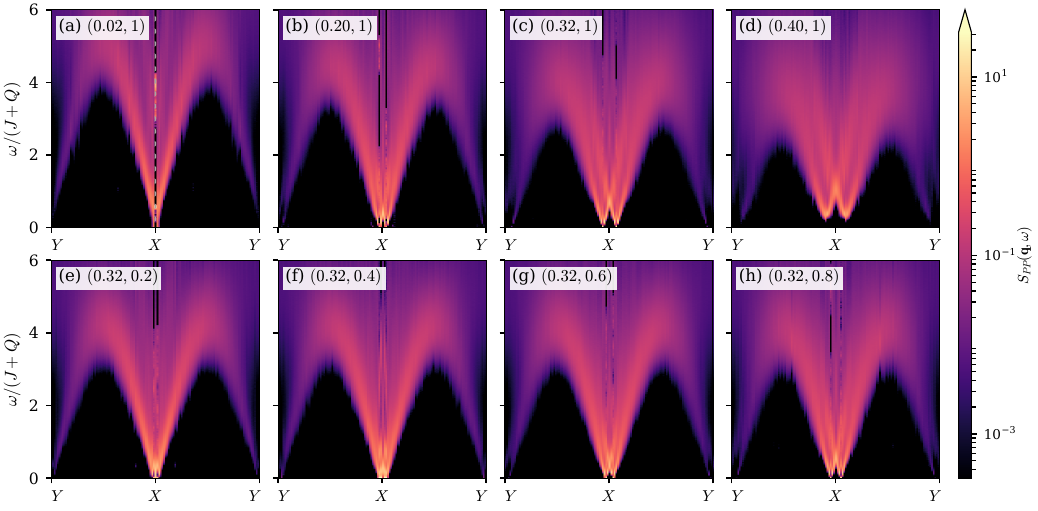}
\caption{Scalar-projector $d_x$ DSF on the complete $Y$--$X$--$Y$ path, $\bq/\pi=(1+s,s)$ with $-1\leq s\leq1$, at $L=\beta=128$. Panel labels give $(g,h)$; the corresponding winding numbers appear in Fig.~\ref{fig:windingchi}. All panels share a common absolute intensity scale, with black indicating zero or sub-threshold density. Near-zero-frequency (quasielastic) weight at the ordering wave vectors is retained, so narrow $\omega\approx0$ peaks include unresolved $\mathcal O(L^{-2})$ rotor-tower contributions.}
\label{fig:scan}
\end{figure*}

\begin{figure*}[t]
\includegraphics[width=\textwidth]{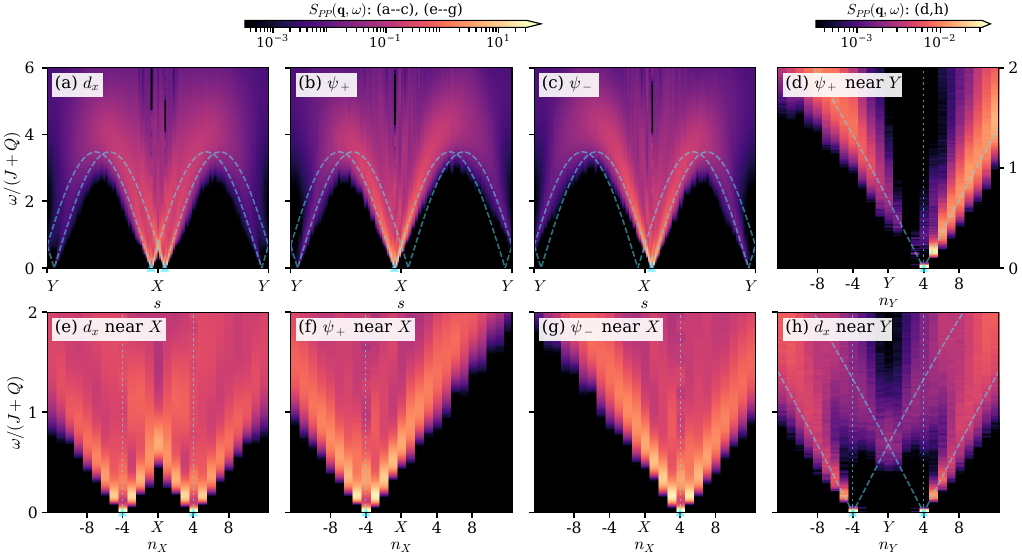}
\caption{Bond spectra along $Y$--$X$--$Y$ and near the shifted minima at $g=0.32,h=1$. (a--c) $d_x,\psi_+,\psi_-$ along $Y$--$X$--$Y$. Cyan dashed curves in (a--d,h) mark the periodic phase dispersion of Sec.~\ref{sec:kernel}, with circular visibility exchanging between $X$ and $Y$. (e--g) Enlargements near $X$; (d,h) $\psi_+$ and $d_x$ enlarged near $Y$ on an enhanced common intensity scale (the remaining panels share one absolute $S$ scale). Zoom coordinates index the $x$-bond momentum as $\bq=Q+n_Q\bm\delta$ ($Q=X,Y$), where $\bm\delta=(2\pi/L)(1,1)$. Cyan triangles and dotted lines mark the shifted wave vectors at $n_Q=\pm w$ ($w=4$): $d_x$ displays both branches, whereas $\psi_+$ selects $-w$ near $X$ and $+w$ near $Y$.}
\label{fig:circular}
\end{figure*}

\subsection{SSE--SAC methods and estimator}
To calculate singlet bond dynamics directly, we evaluate imaginary-time projector correlators $G_{bb'}(\tau)=\langle P_b(\tau)P_{b'}(0)\rangle$ across both bond orientations, combining their Fourier components into the momentum-space correlators $G_O(\bq,\tau)=\langle O_{\bq}(\tau)O_{\bq}^\dagger(0)\rangle$ for all probes of Sec.~\ref{sec:model} (Details in Appendix~\ref{app:methods}). Writing $H=-\sum_a c_a\mathcal O_a$, where $\mathcal O_a$ is a nearest-neighbor bond projector ($c_a=J_b$) or a three-projector column product ($c_a=Q$), the stochastic series expansion (SSE) of the partition function is written as~\cite{Sandvik1999SSE,Sandvik2010AIP,Sandvik2019SSE}
\begin{equation}
Z=\sum_{\sigma}\sum_{n=0}^{\infty}\frac{\beta^n}{n!}
\sum_{a_1,\ldots,a_n}
\left(\prod_{p=1}^n c_{a_p}\right)
\langle\sigma|\mathcal O_{a_n}\cdots\mathcal O_{a_1}|\sigma\rangle.
\label{eq:sse-expansion}
\end{equation}
Since all configuration weights are nonnegative, the staircase $J$--$Q_3$ model is sign-problem-free and accessible to nonlocal loop updates~\cite{Sandvik1999SSE,Syljuasen2002,Syljuasen2003,Evertz2003}. Within this continuous-time expansion~\cite{Sandvik1992TimeCorr,DorneichTroyer2001,Sandvik2010AIP,Sandvik2019SSE}, inserting two bond projectors jointly into the sampled loop graph evaluates the full two-point function, including its off-diagonal matrix elements, without Trotter discretization error. The explicit loop-insertion estimator and its signed extension for diagonal bonds are detailed in Appendix~\ref{app:methods}.

For any probe $O_{\bq}$ with correlator $G_O(\bq,\tau)=\langle O_{\bq}(\tau)O_{\bq}^{\dagger}(0)\rangle$, its DSF is defined by
\begin{equation}
S_O(\bq,\omega)=\frac{1}{2\pi}\int_{-\infty}^{\infty}dt\,
 e^{i\omega t}\langle O_{\bq}(t)O_{\bq}^{\dagger}(0)\rangle,
\label{eq:DSF}
\end{equation}
so that $G_O(\bq,\tau)=\int_{-\infty}^{\infty}d\omega\,e^{-\tau\omega}S_O(\bq,\omega)$. For our circular probes, time reversal maps $O_s(\bq)$ to $O_{-s}(-\bq)=O_s(\bq)^\dagger$, giving equal spectra for this conjugate pair. Detailed balance then gives $G_O(\bq,\tau)=\int_0^\infty d\omega\,S_O(\bq,\omega)[e^{-\tau\omega}+e^{-(\beta-\tau)\omega}]$. We extract excitation energies and slow relaxation directly from imaginary time and reconstruct real-frequency spectra via stochastic analytic continuation (SAC)~\cite{Sandvik1998SAC,Beach2004,Sandvik2016PRE,ShaoSandvik2023}.

Throughout this section, we focus on the combinations of
$\mathrm{SU}(2)$-scalar bond-projector DSF, 
defined as $d_x,u,v,\psi_\pm,K_\pm$ in Sec.~\ref{sec:model}, 
which resolve the harmonics and chirality of phason. 
Unless noted otherwise, spectra are shown at $L=\beta=128$ around our reference point $(g,h)=(0.32,1)$, with simulation and continuation details given in Appendix~\ref{app:methods}. Finite-size scaling is shown in Fig.~\ref{fig:phasonfss}, and comparisons with diagonal-dimer, rank-two tensor, and spin probes follow in Sec.~\ref{sec:channels}.

\subsection{\texorpdfstring{Helical displacement and circular selection on $Y$--$X$--$Y$ momentum path}{Helical displacement and circular selection on Y-X-Y momentum path}}\label{sec:xy}
We first scan momentum along the helix axis through $X$ on the unfolded path $\bq/\pi=(1+s,s)$ ($-1\le s\le1$), which connects two periodic copies of $Y$ and shows directly how the spatial twist splits the singlet spectrum. Because the bond-order vector $(\mathcal V_x,\mathcal V_y)$ rotates uniformly along $\ks$, a real bond probe $d_x$ couples to its projection $\cos(\ks\cdot\br+\phi_0)$, mixing $\Psi$ and $\Psi^*$ equally. Consequently, the single columnar soft point at $X$ splits into two displaced branches at $X\pm\ks$, just as a magnetic helix splits a Bragg peak~\cite{ChaikinLubensky}. In Fig.~\ref{fig:scan}, a pair of soft minima emerges symmetrically on either side of $X$, with a linearly dispersing cone rising from each minimum. Since a local phase fluctuation $\tilde\phi$ couples to $\Psi$ at $\ks+\bp$ and to $\Psi^*$ at $-\ks+\bp$ with identical energy $E_\phi(\bp)$, these two cones are conjugate images of one collective phason rather than two independent excitations.

Tuning $(g,h)$ shifts the preferred wave number $k_{0\parallel}=-\lambda_L/a_\parallel$ in Eq.~\eqref{eq:lifshitz-square}. Increasing $h$ at fixed $g$ [Figs.~\ref{fig:scan}(e--h,c)] or increasing $g$ at $h=1$ [Figs.~\ref{fig:scan}(a--c)] pushes the branches further apart, as expected when the Lifshitz coupling grows with the modulated exchange $Jh$ relative to the $Q$-dominated stiffness. On a finite torus, however, periodic boundary conditions quantize the helical wave vector in steps of $\bm\delta_L=(2\pi/L)(1,1)$ and introduce a small strain $\ks-\bm k_0$. Near crossovers between adjacent winding sectors, changing the sector requires a topological phase slip that suppresses the VB amplitude along an entire line across the lattice. This barrier inhibits tunneling between sectors and traps finite-size Monte Carlo runs in neighboring windings, which we compare directly with static susceptibilities in Fig.~\ref{fig:windingchi}.

However, a shifted minimum in the spectrum does not by itself establish long-range helical order, since the Lifshitz coupling shifts the quadratic bond stiffness minimum to $\bm k_0$ even in a disordered phase, analogous to diffuse satellites above the ordering temperature of a helimagnet~\cite{Hornreich1975,ChaikinLubensky}. Indeed, on the N\'eel side of the transition $g_c(h=1)\simeq0.3415$~\cite{Zhao2020HVB} at $(g,h)=(0.40,1)$ [Fig.~\ref{fig:scan}(d)], the bond spectrum still exhibits shifted minima near $X$, yet they remain gapped and lack the strong quasielastic spectral weight from slow decay at the shifted wave vectors that distinguishes ordered HVB states.

At our reference point $(g,h)=(0.32,1)$, the diagonal ensembles realize the helical wave vector $\ks=-(\pi/16)(1,1)$ ($w=L/32$, giving $w=4$ at $L=128$). In Fig.~\ref{fig:circular}, the cyan dashed curves show the nearest-cell dispersion Eq.~\eqref{eq:Elat} centered at these shifted wave vectors, evaluated with the single velocity $c_\parallel=2.461(30)$ extracted below without further fitting. Even in the presence of the multi-bond $Q_3$ interaction and nearby continua, this nearest-cell curve follows the lower edge of the intense dispersing band over most of the Brillouin-zone cut before merging into higher-energy amplitude and spin-pair excitations, suggesting that the effective phase stiffness is predominantly short-ranged.

We extract $c_\parallel$ directly from imaginary-time correlators without analytic continuation. A charge-one probe simultaneously shifts the uniform rotor angular momentum via $e^{i\phi_0}$ and creates a propagating phason at offset $\bp=\bq-\bq_c$ via $\tilde\phi$. Because the uniform and fluctuating sectors decouple in the Gaussian action, dividing out the fitted rotor correlator $C_1(\tau;\Itot,\beta)$ (with $\Itot$ determined at $\bq_c$) removes the slow zero-mode decay of uniform phase motion on the finite torus and isolates the propagating mode,
\begin{align}
\frac{G_{\psi}(\bq_c+\bp,\tau)}{C_1(\tau;I_{\rm tot},\beta)}
&\simeq Z_{\bp}\mathcal K_{E_{\bp}}(\tau)
 +F_{\bp}\mathcal K_{\Omega_{\bp}}(\tau),\nonumber\\
\mathcal K_E(\tau)&\coloneqq \frac{e^{-E\tau}+e^{-E(\beta-\tau)}}{1-e^{-\beta E}},
\label{eq:shell-time-fit}
\end{align}
where $\Omega_{\bp}>E_{\bp}$ absorbs faster multiphason and amplitude relaxation. We label discrete longitudinal momentum offsets from $\bq_c$ by $\bp=\pm j\bm\delta_L$, with $j=1,2,\dots$ and $\bm\delta_L=(2\pi/L)(1,1)$. Fitting the finite-momentum excitation energies across various $L$ to
\begin{equation}
 E_{\bp}^{2}=\Delta^2+c_\parallel^2p_\parallel^2,
 \qquad |p_\parallel|=\frac{2\sqrt2\pi j}{L},\quad j=1,2,\ldots,
\label{eq:shell-velocity-fit}
\end{equation}
yields $c_\parallel=2.461(30)$ and $\Delta^2=0.0014(18)$ [Fig.~\ref{fig:phasonfss}(a)]. Any residual lattice-locking gap is therefore bounded by $\Delta\lesssim0.07$, well below the excitation energy $E_1\simeq0.17$ at the smallest nonzero momentum offset ($j=1$) for $L=128$. This bound is consistent with our massless-phason description on accessible length and energy scales, although an exponentially small gap from high-order commensurability pinning cannot be ruled out~\cite{LeeRiceAnderson1974,Bak1982,Gruner1988}.

Finite-size scaling clearly separates propagating phasons from uniform sliding. At the smallest nonzero momentum offset ($j=1$, $|\bp|\propto L^{-1}$), the excitation energy $E_1$ softens linearly as $L^{-1}$ up to $L=128$ for both $\beta=L$ and $\beta=2L$ [Fig.~\ref{fig:phasonfss}(b)]. By contrast, the uniform phase forms a compact-rotor tower of states with level spacing $(2\Itot)^{-1}\propto V^{-1}\propto L^{-2}$ that restores continuous phase symmetry on a finite torus~\cite{Anderson1952}, appearing as intense near-zero-frequency (quasielastic) spectral weight at $\bq_c$ whose temperature and size dependence follows $C_1(\tau)$ [Sec.~\ref{sec:rotortests}, Fig.~\ref{fig:rotorcheck}(a)].

We next turn to the chirality-resolved spectra in Figs.~\ref{fig:circular}(a--c,e--g). Whereas the real operator $d_x$ carries equal weight on both branches around $X$, the complex combinations $\psi_\pm$ each select a single cone at $n_X=\mp w$, as predicted in Sec.~\ref{sec:vertices}. 
Time-reversal symmetry $G_{\psi_+}(\bk,\tau)=G_{\psi_-}(-\bk,\tau)$ guarantees that the two channels carry equivalent information about one phason mode whose displacement measures the helical wave vector. Along each branch, the spectral intensity peaks near the dispersion minimum and decreases with energy following the $1/E_{\bp}$ pole weight, while the modest inner--outer contrast reflects momentum-dependent matrix elements analyzed in Sec.~\ref{sec:poles}.

Finally, Figs.~\ref{fig:circular}(d,h) show a much weaker zone-folded replica near $Y$ arising from the two-site staircase unit cell, similar to the $(\pi,\pi)$ zone-folded Goldstone mode recently observed by SSE--SAC in a square-lattice spin supersolid~\cite{YangSengupta2026Supersolid}. Because $M=(\pi,\pi)$ is a reciprocal-lattice vector of the modulated lattice, $X$ and $Y$ correspond to equivalent crystal momenta. Under the glide reflection $(x,y)\mapsto(y+1,x)$, however, horizontal and vertical bonds are exchanged with a half-cell shift, which reverses the eigenvalues of $\psi_\pm$ under translation by $M$ (Appendix~\ref{app:folded}). As a result, $\psi_+$ selects $n_X=-w$ near $X$ but $n_Y=+w$ near $Y$. This reversal is purely a symmetry-enforced channel inversion rather than a second phason mode or an opposite real-space winding. For a smooth columnar envelope the two sites interfere destructively at $Y$ and constructively at $X$ [Eq.~\eqref{eq:foldedvertices}]. The slow zone-folded weight near $Y$ is about $5\times10^{-4}$ of the primary quasielastic weight near $X$.

\par\vspace*{\fill}
\noindent\begin{minipage}{\columnwidth}
\makeatletter\def\@captype{figure}\makeatother
\includegraphics[width=\columnwidth]{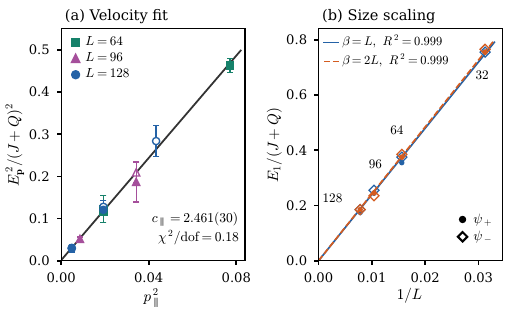}
\caption{Phason velocity and finite-size scaling at $g=0.32,h=1$. (a) Rotor-corrected imaginary-time excitation energies at discrete longitudinal momentum offsets $\bp=\pm j\bm\delta_L$ [$j=1,2,\dots$, $\bm\delta_L=(2\pi/L)(1,1)$] for $\beta=L$, fitted to Eq.~\eqref{eq:shell-velocity-fit} for the indicated system sizes. Filled and open symbols mark momentum points toward and away from $X$, with error bars propagating statistical uncertainties of the fitted finite-momentum excitation energies. (b) Circular SAC peak energies $E_1$ at the smallest nonzero momentum offset ($j=1$) versus $1/L$ at $\beta=L,2L$, plotted with $E_1=a/L$ fits to channel means and centered $R^2$. Panel (b) tracks the continued SAC peak maxima, whereas (a) extracts finite-momentum excitation energies directly in imaginary time.}
\label{fig:phasonfss}
\end{minipage}\par

\begin{figure*}[t]
\includegraphics[width=\textwidth]{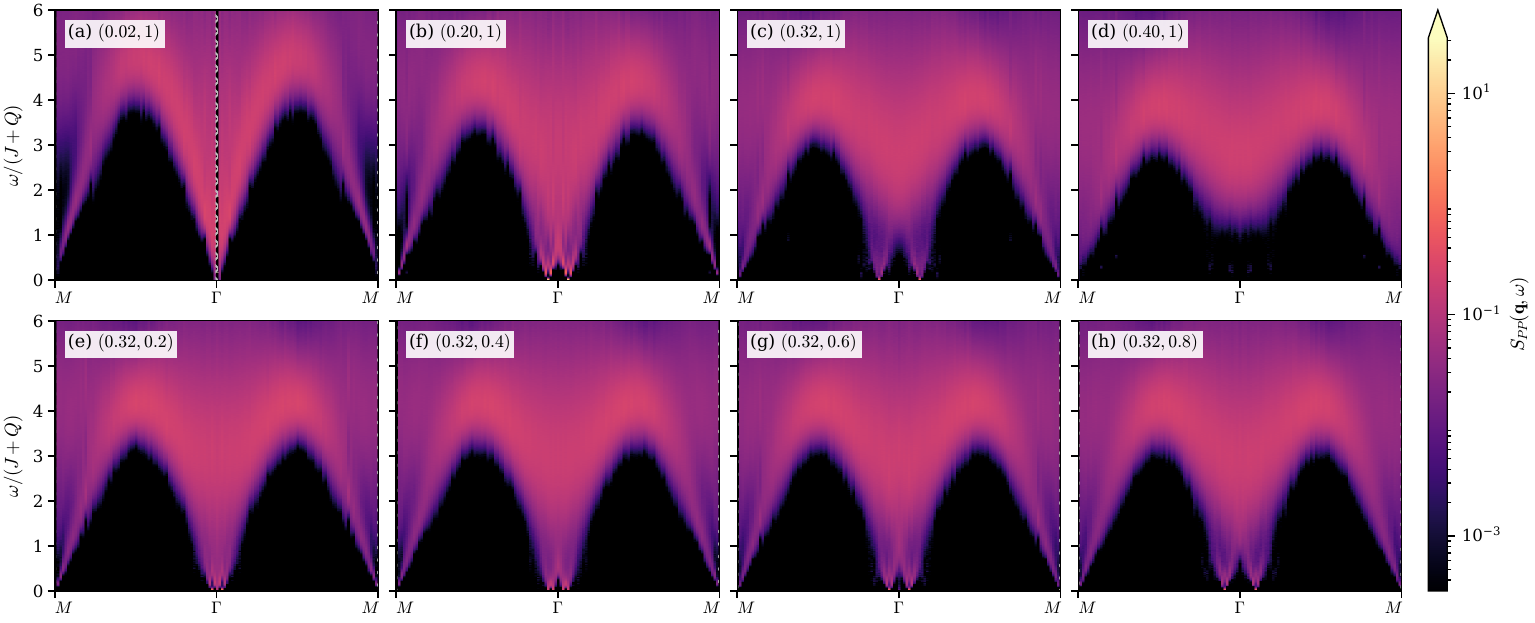}
\caption{Antisymmetric scalar response $v$ along $M$--$\Gamma$--$M$ across the parameter grid of Fig.~\ref{fig:scan}, plotted on a common absolute intensity scale retaining quasielastic weight at the shifted wave vectors. The charge-two low-energy cones shift with the helical wave vector beneath a nearly rigid high-energy band. At $h=0.4$, adjacent winding sectors coexist. Corresponding $d_x$ and $u$ maps appear in Appendix~\ref{app:methods}.}
\label{fig:gmscan}
\end{figure*}

\begin{figure*}[t]
\includegraphics[width=\textwidth]{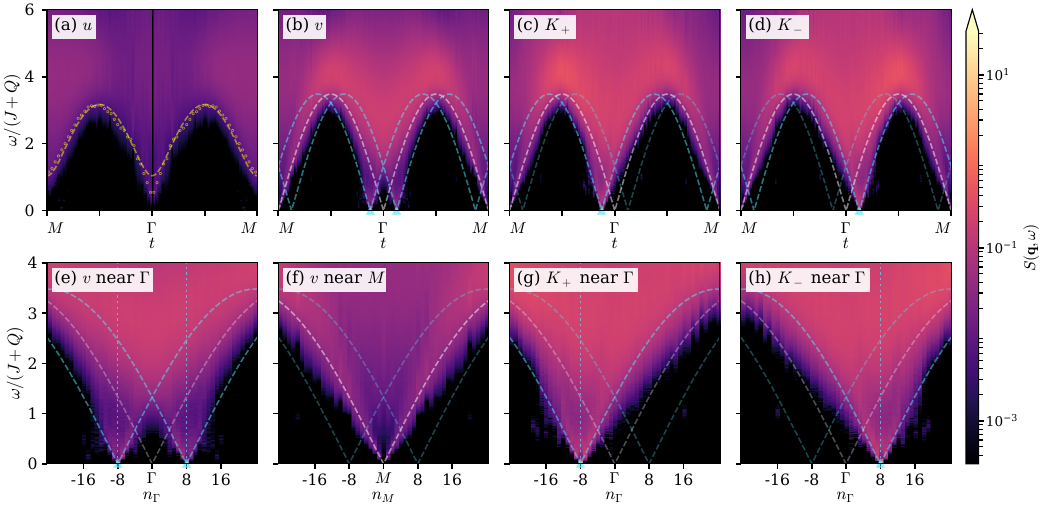}
\caption{Scalar and chirality-resolved second-harmonic spectra along $M$--$\Gamma$--$M$, $\bq/\pi=(t,t)$, at $g=0.32,h=1$. (a--d) Full-path $u$, $v$, $K_+$, and $K_-$. (e--h) Low-energy zooms of $v$ near $\Gamma$ and $M$, and $K_\pm$ near $\Gamma$, plotted against offset $n_Q$ in $\bq=Q+n_Q\bm\delta$. All panels share one absolute $S$ scale. In (a), yellow circles track the $2\%$ cumulative-weight contour fitted by Eq.~\eqref{eq:amplitude} (dashed yellow line, $\Delta_b=1.04$, $A_b=2.99$); the $\Gamma$ column, dominated by its disconnected weight, is omitted. Dashed curves in (b--h) show the nearest-cell phase dispersion $\sqrt2c_\parallel|\sin\pi(t-t_c)|$ evaluated with the same velocity $c_\parallel=2.461$ for the second-harmonic wave vectors $\Gamma\pm2\ks$ ($t_c=\pm1/8$, $n_\Gamma=\pm8$, cyan) and neutral branch ($t_c=0,\pm1$, white).}
\label{fig:mgm}
\end{figure*}

\subsection{\texorpdfstring{Second-harmonic phase and amplitude responses on $M$--$\Gamma$--$M$}{Harmonic phase and amplitude responses on M-Gamma-M}}\label{sec:mgm}
We now examine the diagonal path $M$--$\Gamma$--$M$ [$\bq/\pi=(t,t)$, $-1\le t\le1$], which avoids the shifted columnar ordering wave vectors $X/Y\pm\ks$ and isolates the composite and phase-neutral responses in Table~\ref{tab:dict}. Physically, as the local columnar orientation completes one full $2\pi$ revolution along the helix, the bond anisotropy $v\propto P_x-P_y$ alternates between $x$- and $y$-dominant bonds, thus creating a density wave at $2\ks$ with half the helical period. Rigidly sliding the helix advances this anisotropy wave twice as fast in phase, so the soft cones at $\Gamma\pm2\ks$ form a charge-two ($|\ell|=2$) spatial harmonic of the same collective phason (Sec.~\ref{sec:rotortests}), dispersing with the identical velocity $c_\parallel$.

Figure~\ref{fig:gmscan} follows this harmonic across the $(g,h)$ plane. Throughout the helical phase, soft cones emerge near $\Gamma$ at exactly twice the fundamental displacements of Fig.~\ref{fig:scan}, collapsing onto $\Gamma$ in the unwound VBS limit $(0.02,1)$ and disappearing on the N\'eel side $(0.40,1)$. By contrast, the broad high-energy band remains nearly rigid across the scan, clearly separating the harmonic branch from the gapped scalar continuum. Static susceptibilities confirm this doubled displacement directly in imaginary time (Sec.~\ref{sec:windingchi}).

Around $M=(\pi,\pi)$, the same antisymmetric probe $v$ reveals a distinct phase-neutral branch anchored at $M$ itself. By Eq.~\eqref{eq:Oh}, $v(M)$ is conjugate to the modulation strength $h$, so a slow modulation $\delta h$ locally stretches or compresses the helix and couples $v(M+\bp)$ directly to the longitudinal phase gradient $\partial_\parallel\tilde\phi$. Being invariant under uniform phase shifts, this neutral vertex carries zero phase charge and no rotor weight. Moreover, its derivative form suppresses the pole spectral weight (residue) as $p_\parallel^2/E_{\bp}\propto|\bp|$, in contrast to the $1/E_{\bp}$ enhancement of charged vertices. As a result, the branch at $M$ has vanishing intensity near its minimum and no quasielastic rotor weight at $M$ [Fig.~\ref{fig:mgm}(f)].

At the reference point, Fig.~\ref{fig:mgm}(b,e,f) compares $v$ with the periodic dispersion $\sqrt2c_\parallel|\sin\pi(t-t_c)|$ evaluated using the same velocity $c_\parallel$ without further fitting. Both the second-harmonic cones at $n_\Gamma=\pm8$ and the neutral cone at $M$ track this shared curve at low energy. Because phase fluctuations attenuate a charge-$\ell$ vertex by an $\ell^2$-enhanced Debye--Waller factor and transfer weight into an $\ell^2$-enhanced multiphason sideband (Appendix~\ref{app:theory}), the second-harmonic pole is intrinsically weaker and broader than the fundamental branch. At higher energies away from the second-harmonic wave vectors, it merges into the stronger continuum, so the lower edge visible in Fig.~\ref{fig:mgm}(b) bends smoothly toward the upper band.

The distribution of spectral weight between the inner and outer parts of this cut is set by staircase glide symmetry. Along $\bq=(q,q)$, the glide $(x,y)\mapsto(y+1,x)$ assigns opposite eigenvalues to $d_x\pm d_y$ and reverses them under shifting by the reciprocal vector $M$. Consequently, the inner ($|t|\le1/2$) and outer ($|t|\ge1/2$) halves probe equivalent crystal momenta in opposite glide sectors, confining the second-harmonic response primarily to the inner segment of $v$ and the neutral gradient branch to the outer segment.

On the other hand, the symmetric probe $u\sim|\Psi|^2$ couples to the phase-neutral scalar sector and is dominated by a broad dispersing band above $\omega\approx1\text{--}2$ [Fig.~\ref{fig:mgm}(a)], whose lower cumulative-weight contour defines a band scale $\Delta_b\approx1\text{--}2$ (Appendix~\ref{app:fits}). A faint low-energy tail near $\Gamma$ reflects neutral gradient couplings and two-particle continua such as singlet pairs of gapped spinful excitations (threshold $2\Delta_s\simeq0.44$), while near the zone midpoint its lower edge meets the top of the phason band ($\sqrt2c_\parallel=3.48$), where two-phason and two-triplon thresholds nearly coincide. Because radial amplitude oscillations in an $\mathrm{SU}(2)$ scalar channel readily decay into phase pairs~\cite{Podolsky2011,PodolskySachdev2012,RoseDupuis2018Momentum}, this broad high-energy band is naturally interpreted as a damped amplitude response intertwined with multiparticle continua rather than an isolated sharp quasiparticle.

Finally, combining the cosine bond imbalance $N_c=P_x-P_y$ with the rescaled diagonal-bond sine component $N_s^{\rm o}/r$ [Eqs.~\eqref{eq:harmonic-micro}--\eqref{eq:harmonic-circular}; Appendix~\ref{app:harmonicdata}] separates the conjugate second-harmonic phason branches. Figures~\ref{fig:mgm}(c,d,g,h) show that $K_+$ and $K_-$ obey $G_{K_-}(\bq)=G_{K_+}(-\bq)$ and act as sharp chirality-resolved probes near $\Gamma$, with $K_\pm$ selecting the single soft cone at $n_\Gamma=\mp8$ while suppressing low-energy weight on the opposite side. This coherent response confirms that the bond-anisotropy wave propagates with the handedness of the underlying helix. On the outer segment, glide symmetry suppresses folded harmonic weight and leaves the neutral $M$ branch visible. Since the geometric form factor of $N_s^{\rm o}$ vanishes at $M$, $K_\pm$ nearly coincide there (Appendix~\ref{app:harmonicdata}). At higher energies, a weak $K_+/K_-$ intensity asymmetry between $t<0$ and $t>0$ indicates that the helix chirality also affects short-time singlet correlations.

\section{Quantitative comparison with the effective theory}
\label{sec:comparison}
The effective field theory of Sec.~\ref{sec:model} ties the displaced bond spectra across distinct operators and momenta to a single compact phase coordinate. Specifically, it predicts locked momentum shifts between the fundamental ($X/Y\pm\ks$) and second-harmonic ($\Gamma\pm2\ks$) wave vectors, a common propagating dispersion across all three phase charges, and uniform relaxation governed by one quantum-rotor inertia. In this section, we compare these predictions quantitatively with imaginary-time correlators and fixed-momentum spectral cuts.

\subsection{Winding-sector dependence of static susceptibilities}
\label{sec:windingchi}
Because slowly relaxing modes dominate the time-integrated correlator, the shifted wave vectors can be located directly in imaginary time via the static susceptibility
\begin{equation}
\chi_O(\bq)=\int_0^\beta d\tau\,G_O^{\rm c}(\bq,\tau),
\label{eq:static-chi}
\end{equation}
where $G_O^{\rm c}(\bq,\tau)=G_O(\bq,\tau)-|\langle O_{\bq}\rangle|^2$. A one-point contribution is symmetry-allowed at the staircase reciprocal vectors $\Gamma$ and $M$ for probes of the appropriate symmetry. The subtraction retains slow fluctuations at the shifted wave vectors. For a diagonal helix $\ks=\pm w\bm\delta_L$ with $\bm\delta_L=(2\pi/L)(1,1)$ and integer winding $w\ge0$, the real probe $d_{X/Y}$ sums both conjugate charge-one fields and peaks at $X/Y\pm w\bm\delta_L$, whereas the antisymmetric probe $v$ couples to the charge-two harmonic $\operatorname{Re}\Psi^2$ and peaks at $\Gamma\pm2w\bm\delta_L$. This doubling is a direct kinematic consequence of the $2\ks$ spatial phase of $\Psi^2$, independent of any dispersion model.

\begin{figure}[tbp]
\includegraphics[width=\columnwidth]{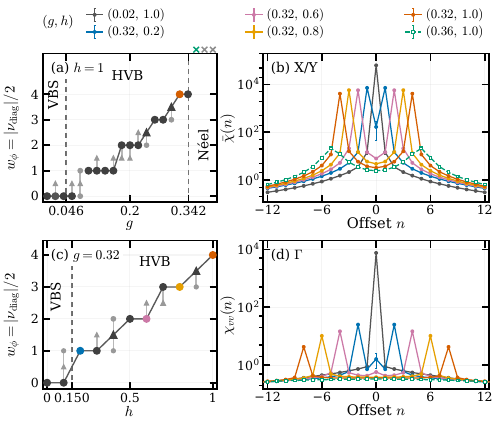}
\caption{Real-space winding and reciprocal-space helix displacement at $L=\beta=128$. (a,c) Diagonal VB-phase circulation $w_\phi=|\nu_{\rm diag}|/2$ across couplings, showing dominant sectors (black circles), chain spread (gray circles), non-diagonal textures (triangles), and unresolved N\'eel-side points (crosses). Vertical dashed lines mark literature phase boundaries $g_c$ in (a)~\cite{Zhao2020HVB,LiuLouChen2026tilted} and a schematic VBS--HVB guide $h_c$ in (c). (b) Fundamental susceptibility near $X/Y$ and (d) second harmonic near $\Gamma$, whose peak offsets follow $n=\pm w$ and $n=\pm2w$ in units of $\bm\delta_L$.}
\label{fig:windingchi}
\end{figure}

Varying $(g,h)$ tunes the optimal wave number $k_{0\parallel}=-\lambda_L/a_\parallel$ in Eq.~\eqref{eq:lifshitz-square}, which the finite torus accommodates in discrete winding sectors. To measure real-space phase topology independently of the spectra, we average local staggered bond differences over a short Monte Carlo window to form a coarse-grained order parameter $\Psi_{\rm loc}(\br)=T_x^P(\br)+iT_y^P(\br)$ (Appendix~\ref{app:methods}) and evaluate its phase circulation around closed diagonal loops $\br_s=(s,s+a)$,
\begin{equation*}
\nu_{\rm diag}(a)=\frac{1}{2\pi}\sum_{s=0}^{L-1}
\operatorname{Arg}\!\left[\Psi_{\rm loc}(\br_{s+1})\Psi_{\rm loc}^{*}(\br_s)\right].
\end{equation*}
Defining $w_\phi=|\nu_{\rm diag}|/2$ yields the integer winding $w$ in diagonal sectors $(\pm w,\pm w)$, while half-integer values identify genuine oblique textures such as $(-1,-2)$. Across the $g=0.32$ scan, Figs.~\ref{fig:windingchi}(a,c) reveal dominant diagonal sectors $w_\phi=1$--$4$, whereas near $h=0.4$ diagonal windings coexist among chains with oblique non-diagonal textures ($w_\phi=3/2$), visualized directly in real space in Fig.~\ref{fig:realspacewindings}.

Figures~\ref{fig:windingchi}(b,d) compare the symmetrized fundamental susceptibility $\bar\chi(n)=[\chi_{xx}(X+n\bm\delta_L)+\chi_{yy}(Y+n\bm\delta_L)]/2$ with the harmonic susceptibility $\chi_{vv}(\Gamma+n\bm\delta_L)$. Throughout the helical phase, the independently extracted real-space windings accurately predict both the fundamental peaks at $n=\pm w_\phi$ and the doubled harmonic peaks at $n=\pm2w_\phi$, directly relating the real-space winding number to the momentum shifts in both phase-charge sectors (analogous to the correspondence between winding and structure-factor peaks in monoaxial chiral magnets~\cite{TakahashiNishikawa2026Nucleation}).

By contrast, at $(g,h)=(0.36,1)$ on the N\'eel side of the transition, real-space VB order vanishes and no harmonic peak appears at $|n|=10$, even though $\bar\chi(n)$ still displays a weak, broad maximum near $|n|=5$. This matches the gapped finite-energy minima seen in Fig.~\ref{fig:scan}(d), because the Lifshitz term shifts the quadratic bond stiffness minimum even without long-range order, whereas phase disorder strongly suppresses the composite harmonic $\operatorname{Re}\Psi^2$. Thus, a shifted peak in $\bar\chi$ alone indicates only short-range Lifshitz fluctuations. Long-range helical order requires coherent real-space winding accompanied by both fundamental and second-harmonic peaks.

\subsection{Phason poles and fixed-momentum spectra}
\label{sec:poles}
\begin{figure}[tbp]
\includegraphics[width=\columnwidth]{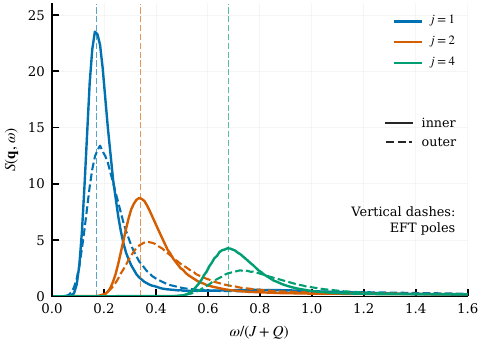}
\caption{Fixed-momentum circular spectra $\psi_+$ at $g=0.32,h=1$. Colors label discrete momentum offsets $\pm j\bm\delta_{128}$ ($j=1,2,4$) from the minimum at $X-4\bm\delta_{128}$ selected by $\psi_+$ in Fig.~\ref{fig:circular}(b). Solid curves are inner cuts at $n_X=-4+j$ (toward $X$), dashed curves outer cuts at $n_X=-4-j$. Vertical dashed lines mark the periodic phase energies $E_j=\sqrt2c_\parallel|\sin(2\pi j/128)|$ using $c_\parallel=2.461$ from the imaginary-time dispersion fit.}
\label{fig:phasoncuts}
\end{figure}
Fixed-momentum cuts of $\psi_+$ resolve the spectral line shapes underlying the intensity maps (Fig.~\ref{fig:phasoncuts}). In the Gaussian phase theory, a charge-one probe at offset $\bp$ excites a single phason pole at $E_\phi(\bp)$. At offsets $j=1,2,4$ on either side of $\bq_c=X-4\bm\delta_{128}$, every cut shows a dominant low-energy peak that follows the lattice dispersion Eq.~\eqref{eq:Elat} evaluated with the same imaginary-time velocity $c_\parallel$. Outer cuts show stronger high-frequency multiparticle weight, and their SAC widths reflect both these continua and continuation broadening rather than intrinsic damping alone. Even so, the low-energy peak positions on both sides of $\bq_c$ agree well with Eq.~\eqref{eq:Elat}.

\subsection{Uniform rotation and harmonic relaxation}
\label{sec:rotortests}
Whereas propagating phasons govern nonzero momentum offsets ($j\ge1$), uniform sliding of the entire helix governs the long-time decay right at the shifted wave vectors $\bq_c$. On a finite torus, the compact uniform angle $\phi_0$ quantizes into the quantum-rotor spectrum $E_m=m^2/(2\Itot)$, so a probe of phase charge $\ell$ relaxes according to the thermal trace $C_\ell(\tau)$ of Eq.~\eqref{eq:rotor}, producing the intense quasielastic peaks at $\bq_c$ in Sec.~\ref{sec:spectra} (as likewise seen at the ordering wave vectors of a spin supersolid~\cite{YangSengupta2026Supersolid}).

\begin{figure}[tbp]
\includegraphics[width=\columnwidth]{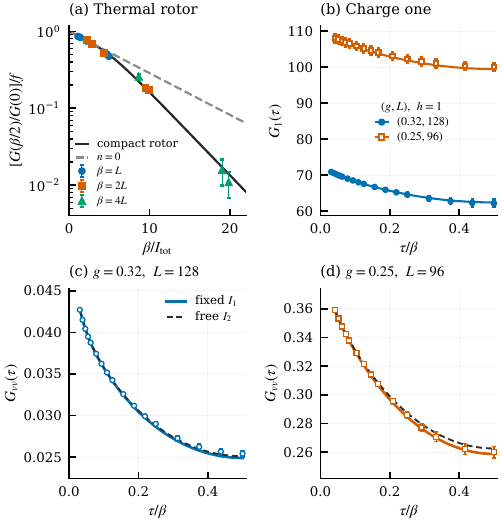}
\caption{Compact quantum-rotor relaxation across temperatures and phase charges at $h=1$. (a) Charge-one midpoint ratio divided by the fitted rotor fraction $f=A/(A+F)$ versus $\beta/\Itot$ at $g=0.32$, holding the $\beta=L$ fit parameters fixed across temperatures; solid and dashed curves show the compact trace and its zero-winding approximation. (b) Absolute charge-one correlators at $(g,L)=(0.32,128)$ and $(0.25,96)$ ($\beta=L$). (c,d) Corresponding charge-two correlators plotted on independent vertical scales; colored solid curves use $I_1$ fixed by charge one, while dark dashed curves fit $I_2$ freely.}
\label{fig:rotorcheck}
\end{figure}

When $\beta$ is comparable to $\Itot$, multiple angular-momentum states are thermally populated and the midpoint correlator at $\tau=\beta/2$ follows a universal curve in $\beta/\Itot$. Fitting $\Itot$ and the rotor weight fraction once at $\beta=L$ for each system size and holding them fixed as temperature varies [Fig.~\ref{fig:rotorcheck}(a)], the charge-one midpoint ratio tracks the compact rotor trace $C_1(\beta/2)$. At lower temperatures, the data clearly depart from the noncompact Gaussian approximation that omits imaginary-time windings around the thermal circle, directly confirming the $2\pi$ compactness of the bond-order phase (Appendices~\ref{app:theory} and~\ref{app:fits}).

The second harmonic provides an independent cross-charge comparison with no additional fit parameters. Because $v$ carries phase charge $|\ell|=2$, its decay at $\Gamma\pm2\ks$ must follow $C_2(\tau)$ governed by the same inertia $I_1$ extracted from the fundamental channel. Fitting each correlator at $\bq_c$ to a rotor component plus one faster exponential [Eq.~\eqref{eq:rotorfit}; Appendix~\ref{app:fits}] and transferring $I_1$ directly into $C_2(\tau)$ reproduces the charge-two relaxation across distinct couplings and lattice sizes [Figs.~\ref{fig:rotorcheck}(b--d)]. At $(g,L)=(0.32,128)$, the fundamental inertia $I_1\simeq114$ agrees closely with a free charge-two fit $I_2\simeq117$; similarly, at $(0.25,96)$, $I_1\simeq126$ matches $I_2\simeq133$. This cross-charge consistency highlights the dual role of phase charge: whereas the uniform rotor excitation cost scales as $\ell^2/(2\Itot)$ (four times larger for $\ell=2$ than for $\ell=1$), the propagating phason dispersion $E_\phi(\bp)$ at equal residual momentum remains strictly independent of $\ell$.

\section{Operator spectroscopies compared}\label{sec:channels}
Having established the spectrum of the $\mathrm{SU}(2)$-scalar bond probes, we now ask how much of this singlet phase dynamics can be seen in conventional magnetic observables. To this end, we classify the operators by their $\mathrm{SU}(2)$ spin rank (Table~\ref{tab:channels}) and compare the scalar projector DSF ($PP$, built from $P_b$) with both the diagonal dimer DSF ($DD$, built from $D_b=S_i^zS_j^z$, widely used in Monte Carlo because of its simple diagonal estimator) and the spin structure factor ($SS$, built from $\bm S_i$).

\subsection{Scalar and diagonal-dimer responses}
On any nearest-neighbor bond $b=(i,j)$, the diagonal dimer $D_b=S_i^zS_j^z$ decomposes into a spin-zero singlet piece and the $zz$ component of a traceless rank-two bond tensor, $Q_b^{zz}=S_i^zS_j^z-\bm S_i\cdot\bm S_j/3$:
\begin{equation}
D_b=\frac1{12}-\frac13P_b+Q_b^{zz}.
\label{eq:DD}
\end{equation}
In an $\mathrm{SU}(2)$-symmetric state, distinct irreducible tensor ranks are orthogonal, so connected correlations and spectra add incoherently,
\begin{equation}
G_{DD}=\frac19G_{PP}+G_{QQ},\qquad
S_{DD}=\frac19S_{PP}+S_{QQ},
\label{eq:decomp}
\end{equation}
with rotational symmetry fixing the coefficient $1/9$ exactly. Acting on a singlet ground state, $Q_b^{zz}$ creates total spin $S=2$ and therefore cannot couple directly to the $S=0$ phason. Because spinful excitations are gapped inside the HVB phase, $D_b$ tracks one-ninth of the scalar phason spectrum wherever the spin-two tensor weight is well separated in energy and imaginary time.

\begin{table}[tbp]
\caption{Spin selection from a singlet initial state (at finite temperature, transitions follow the triangle rule for thermally occupied spin states). Spin rank, phase charge, and bond-order chirality are independent quantum labels.}
\label{tab:channels}
\begin{ruledtabular}
\begin{tabular}{llll}
Probe & Spin rank & Final spin & Singlet phason\\
\hline
SS & 1 & 1 & not directly\\
PP & 0 & 0 & coupling allowed\\
QQ & 2 & 2 & not directly\\
DD & $0\oplus2$ & 0,2 & through PP/9\\
\end{tabular}
\end{ruledtabular}
\end{table}

\begin{figure}[tbp]
\includegraphics[width=\columnwidth]{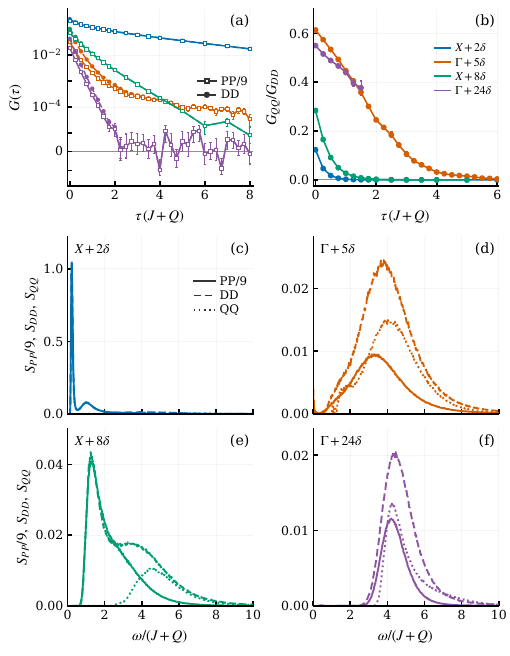}
\caption{Paired $x$-bond scalar and tensor responses at $g=0.32,h=1,L=\beta=96$, with $\bm\delta=(2\pi/96)(1,1)$. The real $x$-bond probes couple to both shifted wave vectors in $X\pm3\bm\delta$ and $\Gamma\pm6\bm\delta$; the cuts shown use the positive-offset side. (a) Absolute DD (filled circles) and PP/9 (open squares) correlators on a symmetric logarithmic scale. (b) Tensor fraction $G_{QQ}/G_{DD}$ with paired jackknife errors, truncated where the DD denominator falls below five standard errors. (c--f) Independent SAC cuts at the same four momenta, displaying PP/9 (solid), DD (dashed), and QQ (dotted) with absolute intensity normalization; QQ is continued directly from paired correlator differences.}
\label{fig:ddpp}
\end{figure}

Figure~\ref{fig:ddpp} resolves this distinction across four representative momenta. At short imaginary times, $G_{QQ}$ contributes substantially to $G_{DD}$ everywhere, exceeding half of the equal-time weight away from the fundamental wave vector. Along the fundamental branch, however, the gapped spin-two tensor decays rapidly in $\tau$, leaving the scalar phason to dominate the long-time tail and the low-energy spectral peak [Figs.~\ref{fig:ddpp}(c,e)]. Near the weaker second-harmonic wave vector and at the $\Gamma$--$M$ midpoint, by contrast, $S_{QQ}$ extends to lower energies and overlaps strongly with the scalar signal [Figs.~\ref{fig:ddpp}(d,f)]. This behavior emphasizes that $\mathrm{SU}(2)$ spin rank $S=2$ ($Q_b^{zz}$) and VB phase charge $|\ell|=2$ are completely independent quantum numbers: the weakened harmonic spectral weight (Sec.~\ref{sec:mgm}) leaves the charge-two scalar mode easily masked by spin-two tensor weight.

This contrast clarifies the practical scope of diagonal-dimer spectroscopy. While its simpler estimator makes $D_b$ economical for locating bright fundamental singlet branches at large lattice sizes, quantitatively recovering absolute scalar weights, probing weak harmonics, or resolving higher-energy continua requires the pure scalar projector $P_b$, especially near magnetic phases where softening spin excitations also close the gap in $Q_b^{zz}$.

\subsection{Singlet versus spin probes and momentum paths}
\begin{figure}[tbp]
\includegraphics[width=\columnwidth]{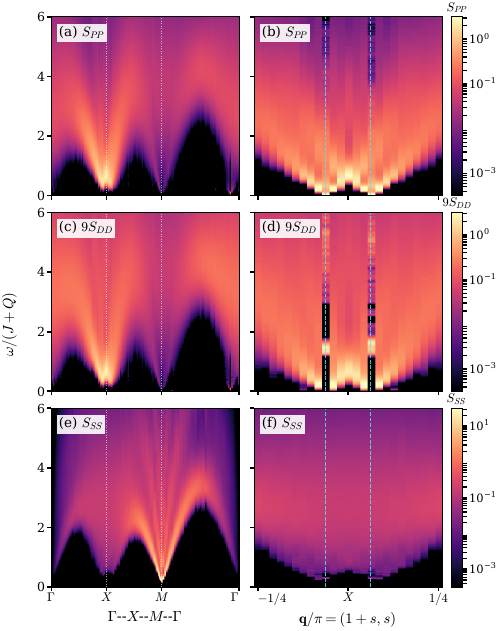}
\caption{Scalar-bond, diagonal-dimer, and spin spectra at $g=0.32,h=1,L=\beta=96$. Rows compare (a,b) $S_{PP}$, (c,d) $9S_{DD}$, and (e,f) $S_{SS}$ along the conventional $\Gamma$--$X$--$M$--$\Gamma$ loop (left) and the helix-aligned cut around $X$ (right). Cyan dashed lines mark the shifted columnar ordering wave vectors $X\pm\ks$; exact $\Gamma$ columns of SS appear as black bars, reflecting total-spin conservation at finite frequency.}
\label{fig:spinpaths}
\end{figure}

Whereas the standard spin structure factor $S_{SS}$ directly resolves helimagnons in a magnetic spiral~\cite{Belitz2006helimagnon,Janoschek2010,Kugler2015,TothLake2015}, the sliding mode of an HVB phase lies entirely in the spin-singlet sector. Because a single spin operator carries $\mathrm{SU}(2)$ rank one, it connects a singlet ground state exclusively to $S=1$ excitations and cannot couple directly to the $S=0$ phason. Figure~\ref{fig:spinpaths} compares $S_{PP}$, $9S_{DD}$, and $S_{SS}$ along both the conventional $\Gamma$--$X$--$M$--$\Gamma$ loop and the helix-aligned cut around $X$. Along both cuts, $9S_{DD}$ captures the bright low-energy phason cone emerging from the fundamental minima $X\pm\ks$ in $S_{PP}$, whereas $S_{SS}$ concentrates its spectral weight into gapped spin-one triplon bands centered at distinct momenta. Faint low-energy side features in $S_{SS}$ arise from gapped triplons propagating in the modulated valence-bond background rather than from a direct singlet-phason pole, while exact total-spin conservation removes all finite-frequency weight at $\Gamma$.

Taken together, these comparisons point to a simple two-part requirement shared with other constrained quantum magnets~\cite{Zhou2022Strings}. Detecting a collective mode requires both an operator in the right symmetry sector and a momentum path that passes through its shifted ordering wave vectors. Along the standard $\Gamma$--$X$--$M$--$\Gamma$ path, for example, the shifted phason minima near $X$ is missed and therefore gives an apparently gapped spectrum. The momentum cut aligned with the helix direction, by contrast, resolves the low-energy cones directly.
\section{Conclusions and discussion}\label{sec:disc}
We have established an effective field theory and operator-resolved spectroscopy for the collective spin-singlet dynamics of a helical valence-bond phase. Across the Brillouin zone, our bond spectra show how the Lifshitz-driven helical modulation shifts the singlet-phason minima in proportion to the probe's phase charge $\ell$, in quantitative agreement with the independently measured real-space winding. Around $X$ and $Y$, switching between the chirality-resolved probes $\psi_\pm$ exchanges the selected $|\ell|=1$ branches at $\pm\ks$. Along $M$--$\Gamma$--$M$, the antisymmetric operator $P_x-P_y$ resolves both a charge-two spatial harmonic at $\Gamma\pm2\ks$, whose conjugate phason branches are separated by $K_\pm$, and an unshifted phase-neutral ($\ell=0$) gradient branch at $M$. All three phase-charge sectors are consistent with a single phason velocity, and finite-size scaling up to $L=128$ for the fundamental branch supports massless propagation within accessible length and energy scales.

Right at each shifted wave vector $\bq_c$, long-time bond relaxation probes uniform sliding of the helix on the finite torus, changing the rotor angular momentum by one and two quanta in the fundamental and second-harmonic channels, respectively. A single phase inertia determined from the fundamental channel reproduces both the temperature dependence across system sizes and the faster $|\ell|=2$ relaxation without introducing a separate inertia parameter, showing that global sliding and linear propagation arise from the same compact spin-singlet phase field.

\subsection{Experimental access to singlet phase dynamics}
Detecting HVB phasons experimentally requires probes sensitive to $\Delta S=0$ scalar bond correlations rather than single-spin flips. At optical momenta, nonresonant magnetic Raman scattering accesses this bond-projector channel via the Fleury--Loudon exchange vertex~\cite{FleuryLoudon1968,ShastryShraiman1990,Lemmens2003Raman}, as demonstrated for scalar modes in Ca$_2$RuO$_4$~\cite{Souliou2017ScalarRamanHiggs}. In particular, combining circularly polarized incident light with a diagonal linear analyzer along $(\hat x+\hat y)/\sqrt{2}$ weights orthogonal square-lattice bonds with relative phase $\pm\pi/2$, preserving the off-diagonal bond interference needed for our chirality-resolved channels. Similar polarization schemes have recently been used to probe chiral and quantum-geometric responses in quantum magnets~\cite{Wang2026RamanQuantumMetric,Yamazaki2026RamanQGT}. Sensitivity to $\psi_\pm$ or $K_\pm$ then arises whenever superstructure Umklapp folds a shifted wave vector to the optical zone center. Unlike nonlinear optical second-harmonic generation~\cite{BradlynAbbamonte2024SecondOrder}, the charge-two branch at $\Gamma\pm2\ks$ is a linear two-point response of a composite bond operator.

To resolve the shifted wave vectors $X/Y\pm\ks$ and $\Gamma\pm2\ks$ directly at finite momentum, indirect magnetic RIXS~\cite{VanDenBrink2007,Forte2008BimagnonRIXS,Ament2011RIXS,Bisogni2012BimagnonI,HeDattaYao2020,Revelli2019} provides a natural $\Delta S=0$ bond probe, already established for dispersive two-triplon excitations in cuprates~\cite{Tseng2023TwoTriplon} as well as circular-dichroism studies of chiral phonons and altermagnetic magnons~\cite{Ueda2023ChiralPhononRIXS,Biniskos2025CrSbRIXS}. Because an $\mathrm{SU}(2)$-invariant HVB phase carries its chirality in the singlet bond sector rather than in polarized-neutron spin correlations~\cite{KoyamaHattori2026}, projecting our multi-bond spectral matrix onto a material-specific indirect RIXS vertex and comparing intensities at $\pm\ks$ under polarization, azimuthal, and domain reversal offers a practical way to separate intrinsic singlet helical dichroism from scattering-geometry and birefringence effects~\cite{Takegami2025MnTeRIXS,Nag2025BirefringenceRIXS}.

\subsection{Symmetry origin and broader applicability}
Although our numerical results focus on the staircase $J$--$Q_3$ model, the underlying symmetry mechanism is general. The Lifshitz invariant from the glide reflection of the staircase modulation underlines the helical winding. 
In a noncentrosymmetric chiral magnet, the Dzyaloshinskii--Moriya interaction introduces an analogous linear-gradient Lifshitz term that favors a fixed handedness~\cite{Dzyaloshinskii1964Helix,Belitz2006helimagnon}. Alternatively, competing exchange interactions in centrosymmetric magnets can produce degenerate minima at $\pm\ks$, selecting a finite helical wave vector without favoring a specific chirality~\cite{Yoshimori1959Spiral}. The influence of spatial modulation on excitation spectra extends beyond helical order. In magnonic quasicrystals, for example, the positions and intensities of additional spin-wave branches reflect the underlying quasiperiodic diffraction pattern~\cite{Yuan2027Quasicrystal}.

Once the modulation can slide, both mechanisms yield the same spectroscopic signature within a single chiral response. Static order fixes $\ks$ independently, and any probe sensitive to the $\ell$-th spatial harmonic couples to the sliding phase at a momentum shifted by $\ell\ks$ from its unmodulated ordering wave vector. In a helical magnet, the corresponding fundamental response is accessed through inelastic neutron scattering from in-plane spin fluctuations transverse to the local magnetization~\cite{Janoschek2010,Kugler2015}. Comparing static ordering wave vectors with phase dynamics likewise points to analogous diagnostics in Rydberg floating phases~\cite{Zhang2025FloatingRydberg} and moir\'e superlattices~\cite{GaoKhalaf2022Phasons}, where, as in charge-density waves, a finite gap at the shifted wave vector directly measures the strength of lattice or disorder pinning against sliding~\cite{Kim2023MassivePhason,Delacretaz2017CDW}.

\subsection{Quantum geometry of the sliding state}
The quantum geometry tensor reflects how the ground state responds to the change of preferred helix. Let $\lambda_a$ ($a=1,\ldots,n$) denote $n$ tunable parameters, such that a perturbation of the Hamiltonian is $\delta H=\sum_a F_a\,\delta\lambda_a$, with $F_a=\partial H/\partial\lambda_a$. In a helical magnet these parameters could be the strengths of Dzyaloshinskii--Moriya interactions or competing exchange couplings that tune the helix. For a nondegenerate ground state the quantum geometry tensor is~\cite{ProvostVallee1980,VenutiZanardi2007,You2007FidelityDSF}
\begin{equation}
\mathcal Q_{ab}=\int_{0^+}^{\infty}d\omega\,\frac{S_{F_aF_b}(\omega)}{\omega^2}
=\int_0^\infty d\tau\,\tau\,G^{c}_{F_aF_b}(\tau),
\label{eq:qgt}
\end{equation}
where $G^{c}_{F_aF_b}(\tau)=\langle F_a(\tau)F_b(0)\rangle-\langle F_a\rangle\langle F_b\rangle$. Its real part is the quantum metric $g_{ab}={\rm Re} \mathcal Q^c_{ab}$ measuring the ground-state fidelity under the parameter variations, while its imaginary part is the quantum anomaly $f_{ab}={\rm Im} \mathcal Q^c_{ab}$ giving the Berry curvature~\cite{Torma2023Geometry}. 

Our operator-resolved DSFs suggest a way to isolate the phason contribution to this metric. In our case, fluctuation of the staircase modulation $h$ changes the longitudinal Lifshitz coefficient $\lambda_L$, and $F_h=-J\sqrt{2V}\,v(M)$ couples to it as Eq.~\eqref{eq:Oh} explained. Equation~\eqref{eq:qgt} then relates the quantum metric directly to the antisymmetric bond spectrum measured in Sec.~\ref{sec:mgm},
\begin{equation}
g_{hh}
=2VJ^2\!\int_{0^+}^{\infty}\!d\omega\,\frac{S_v(M,\omega)}{\omega^2}
=2VJ^2\!\int_0^\infty\!d\tau\,\tau\,G_v^c(M,\tau).
\label{eq:metric-staircase}
\end{equation}
With a small nonzero longitudinal $\bp$, the fluctuation $\delta h(\br)=\delta h_{\bp}\cos(\bp\cdot\br)$ couples to $[v(M+\bp)+v(M-\bp)]/2$ with the same coefficient $-J\sqrt{2V}$. The two Fourier components have equal spectral weight and distinct momenta, so the metric for this fluctuation amplitude is $g^{\cos}_{hh}(\bp)=VJ^2\int_{0^+}^\infty d\omega\,S_v(M+\bp,\omega)/\omega^2$. The phason contribution is weighted by the helix response $dk_{0\parallel}/dh$ through the gradient vertex in Eq.~\eqref{eq:app-source-pitch}. This gives a concrete route for studying quantum geometry via DSFs that can also be evaluated in imaginary time~\cite{Schwandt2009,Albuquerque2010,WangTroyer2015,Ezzell2026Fidelity,Zanardi2007ThermalBures}, complementing spectroscopic probes of quantum geometry in solids and quantum magnets~\cite{OzawaGoldman2018,Yu2020QGT,Hauke2016QFI,Balut2025IXSGeometry,OnishiFu2025QuantumWeight,Kang2025QGT,Wang2026RamanQuantumMetric,Yamazaki2026RamanQGT}.

\begin{acknowledgments} 
We thank Chengkang Zhou, Zijian Xiong, Zheng Yan, Xue-Feng Zhang, Hui Shao, Changle Liu, Dao-Xin Yao, Nic Shannon, and Anders W. Sandvik for valuable discussion. 
We also thank the Supercomputer Center, the Institute for Solid State Physics, the University of Tokyo, for the use of the facilities (2026-Ea-0015). 
J.T. acknowledges support from JSPS KAKENHI Grant Numbers JP25K17310, JP25H01391, JP25H01388, JP25K24845, and JP25K24848.
N.K. acknowledges support from JSPS KAKENHI Grant Number 23K25789. 
Z.-Y. N. acknowledges inspiration from Hatsune Miku.

\end{acknowledgments}
\section*{Data Availability}
Upon publication of the final accepted manuscript, the numerical datasets supporting the findings of this study, together with a minimal sample SSE--SAC code reproducing the quantum Monte Carlo dynamical calculations, will be made publicly available.
\appendix
\section{Effective field theory, symmetry selection, and operator matching}
\label{app:theory}\label{app:matching}

\subsection{Helical saddle, amplitude mode, and amplitude--phase coupling}
Substituting $\Psi=\rho e^{i\theta}$ into the Euclidean action Eq.~\eqref{eq:SE} and completing the square in Eq.~\eqref{eq:lifshitz-square} yields the effective radial potential at the optimal helical wave vector (neglecting lattice locking),
\begin{equation}
U_{\mathrm{eff}}(\rho)=U(\rho^2)
-\frac{\lambda_L^2}{2a_\parallel}\rho^2.
\label{eq:app-radial-potential}
\end{equation}
Its minimum fixes the equilibrium amplitude $\rho_0$, and its curvature $m_\eta^2=U_{\mathrm{eff}}''(\rho_0)$ sets the Gaussian amplitude gap $\Delta_\eta^2=m_\eta^2/\kappa_\tau$. For a standard quartic potential $U=r\rho^2/2+u\rho^4/4$, this gives $\rho_0^2=-r_{\mathrm{eff}}/u$ and $\Delta_\eta^2=2u\rho_0^2/\kappa_\tau$ with $r_{\mathrm{eff}}=r-\lambda_L^2/a_\parallel$: the Lifshitz twist deepens the ordered minimum without gapping the phase coordinate. On a finite torus, discrete momentum quantization can enforce a strained wave vector $\ks\ne\bm k_0$, which shifts $r_{\mathrm{eff}}$ upward by $a_\parallel(\ks_{\parallel}-k_{0\parallel})^2+a_\perp \ks_{\perp}^2$ and slightly reduces both $\rho_0$ and $\Delta_\eta$.

Because strained helices or amplitude-dependent stiffnesses permit a linear derivative coupling $\gamma\,\eta\,\partial_\parallel\tilde\phi$, integrating out the gapped amplitude fluctuations shifts the quadratic phase kernel $A_\phi\to A_\phi-\gamma^2 p_\parallel^2/A_\eta$. This elimination renormalizes the temporal susceptibility and spatial stiffnesses and generates higher-derivative corrections while preserving massless phase propagation at $\varepsilon_{\rm lock}=0$. Throughout, $\chi_\phi$ and $K_i$ denote these renormalized low-energy couplings, whereas at finite energies above the phason regime the scalar channel mixes damped radial fluctuations~\cite{RoseDupuis2018Momentum} with two-particle continua (Sec.~\ref{sec:mgm}). Meanwhile, the uniform angle $\phi_0$ decouples from finite-momentum modes and quantizes according to the planar rotor spectrum Eq.~\eqref{eq:rotor-H} rather than the $\bp\to0$ limit of the Gaussian propagator, while weak lattice commensurability enters only through a small pinning mass $E_{\bp}^2=\Delta^2+c_\parallel^2p_\parallel^2+c_\perp^2p_\perp^2$ (bounded in Sec.~\ref{sec:xy}).

\subsection{Compact rotor and thermal-circle winding}
\label{app:rotorwinding}
On a finite torus at temperature $T=1/\beta$, the $2\pi$ periodicity of $\phi_0$ restricts the rotor eigenstates to integer angular momenta $m\in\mathbb Z$. Completing the square in the exponent of the thermal trace Eq.~\eqref{eq:rotor} and applying Poisson resummation converts the sum over angular-momentum levels into a dual sum over imaginary-time windings,
\begin{align}
C_\ell(\tau)&=e^{-\ell^2\tau(\beta-\tau)/(2\Itot\beta)}
\frac{\sum_n\epsilon^{n^2}\cos(2\pi n\ell\tau/\beta)}
{\sum_n\epsilon^{n^2}},\nonumber\\
\epsilon&=e^{-2\pi^2\Itot/\beta}.
\label{eq:poisson}
\end{align}
Here $n\in\mathbb Z$ counts topological windings $\phi_0(\beta)=\phi_0(0)+2\pi n$ around the Euclidean thermal circle, weighted by the instanton action $2\pi^2\Itot n^2/\beta$. At low temperatures ($\beta\gg\Itot$), summing over all winding sectors projects onto the nondegenerate $m=0$ rotor ground state and yields exponential decay governed by the rotor gap $\ell^2/(2\Itot)$. By contrast, retaining only the trivial sector $n=0$ gives a noncompact Gaussian relaxation that misses the compact $m=0$ projection~\cite{Roscilde2023Rotor}.

\subsection{Phason propagator and multiphason vertices}
Inverting the quadratic phase action Eq.~\eqref{eq:phaseaction} at bosonic Matsubara frequencies $\omega_n=2\pi n/\beta$ and $\bp\ne0$ gives the Euclidean phason propagator~\cite{TongQFT}
\begin{align}
D_\phi(\bp,i\omega_n)
&=\frac{1}{\chi_\phi\omega_n^2+
K_\parallel p_\parallel^2+K_\perp p_\perp^2},\nonumber\\
D_\phi(\bp,\tau)
&=\frac{\cosh[E_{\bp}(\beta/2-\tau)]}
{2\chi_\phi E_{\bp}\sinh(\beta E_{\bp}/2)}.
\label{eq:app-propagator}
\end{align}
Any probe whose linear phase expansion takes the form $\delta O_{\bm Q+\bp}\simeq g_O(\bp)\tilde\phi_{\bp}$ therefore acquires the connected correlator $|g_O|^2 D_\phi(\bp,\tau)$, corresponding to a zero-temperature single-phason pole weight $Z=|g_O|^2/(2\chi_\phi E_{\bp})$ at energy $E_{\bp}$. Undifferentiated charged vertices have momentum-independent couplings $g_O$, giving the infrared enhancement $Z\propto 1/E_{\bp}$, whereas a phase-gradient vertex ($g_O\propto p_\parallel$) yields $Z\propto p_\parallel^2/E_{\bp}$ and vanishes linearly at $\bp\to0$. For charged probes, the uniform rotor factor $e^{i\ell\phi_0}$ multiplies the imaginary-time propagator, producing a frequency convolution with rotor transitions rather than an independent propagating branch.

At nonlinear order, the Gaussian correlation of a phase-charge-$\ell$ exponential vertex expands as
\begin{equation}
\big\langle e^{i\ell\tilde\phi(x)}e^{-i\ell\tilde\phi(0)}\big\rangle
=e^{-\ell^2D_\phi(0)}\sum_{n\ge0}\frac{[\ell^2D_\phi(x)]^n}{n!},
\label{eq:app-vertex-expansion}
\end{equation}
with spacetime coordinate $x=(\br,\tau)$. The $n=1$ term gives the coherent single-phason pole attenuated by a Debye--Waller factor $e^{-\ell^2 D_\phi(0)}$, while $n\ge2$ generates multiphason continua above threshold $E_{\bp}$ whose relative weight grows with $\ell^2$. Higher spatial harmonics ($\ell>1$) are therefore intrinsically weaker at the pole and more strongly dressed by multiphason sidebands than the fundamental ($\ell=1$) channel.

\subsection{Symmetry selection rules}
Spin rank, phase charge, and lattice little-group representations govern transition matrix elements independently. For any little-group symmetry $R$ transforming a probe as $RO_{\bq}R^{-1}=\chi_O O_{\bq}$ and energy eigenstates as $R|i\rangle=r_i|i\rangle$, a nonzero transition amplitude requires
\begin{equation}
r_f^* r_i \chi_O = 1.
\label{eq:app-selection}
\end{equation}
Acting on a spin-singlet ground state ($S=0$), the $\mathrm{SU}(2)$ triangle rule restricts scalar-bond (PP), spin-dipole (SS), and rank-two tensor (QQ) probes to final total spin $S_f=0$, $1$, and $2$, respectively. Note that exact symmetry selection rules differ from kinematic or form-factor suppressions. For instance, $S_{SS}(\Gamma,\omega>0)=0$ vanishes identically by total-spin conservation, whereas a derivative vertex or sublattice form-factor node suppresses spectral intensity at a high-symmetry point without opening an excitation gap.

\subsection{\texorpdfstring{Modulation source at $M$}{Modulation source at M}}
Differentiating the staircase Hamiltonian Eq.~\eqref{eq:H} establishes $v(M)$ as the exact microscopic operator conjugate to the exchange modulation strength $h$ [Eq.~\eqref{eq:Oh}]. In the continuum field theory, varying $h$ modulates the Lifshitz parameter $\lambda_L$, generating a source $o_h=-\delta S_{\mathrm{eff}}/\delta h$ whose leading phase-odd piece is $-(\partial_h\lambda_L)\rho^2\partial_\parallel\theta$. Differentiating the equilibrium saddle condition $f_k(k_0,h)=0$ of the free-energy density $f(k,h)$ relates its amplitude directly to the static wave-vector susceptibility,
\begin{equation}
\Lambda_0=-f_{kh}(k_0,h)=K_\parallel\frac{dk_0}{dh},
\label{eq:app-source-pitch}
\end{equation}
alongside symmetry-allowed neutral amplitude terms.

\subsection{Periodic lattice dispersion and sublattice form factors}
Expanding the cell-rotor lattice regularization Eq.~\eqref{eq:cell-rotor} about $\theta_{\bm R}=\ks\cdot\bm R+\phi_0$ with effective couplings $\mathcal J_\mu=J_\mu^{\rm rot}\cos(\ks\cdot\bm a_\mu-A_\mu)$ yields the periodic phase dispersion $E_{\mathrm{lat}}^2(\bp)=4U\sum_\mu \mathcal J_\mu\sin^2(\bp\cdot\bm a_\mu/2)$. Because the two-site staircase unit cell has area two, identifying $\chi_\phi=1/(2U)$, $c_\parallel^2=2U\mathcal J_1$, and $c_\perp^2=2U\mathcal J_2$ reproduces Eq.~\eqref{eq:Elat} while preserving the continuum long-wavelength velocities. Evaluating Eq.~\eqref{eq:Elat} at $\bp=\bq-\bm Q-\ell\ks$ shifts the dispersion minimum to the wave vector of the $\ell$-th spatial harmonic without multiplying the excitation energy scale by $\ell$. Along the diagonal path $\bq=\pi(t,t)$, interference between the two sites of the staircase unit cell yields even and odd sublattice form factors proportional to $\cos^2(\pi t/2)$ and $\sin^2(\pi t/2)$, modulating spectral visibility across the zone without altering the underlying phase dispersion.

\subsection{Folded circular selection on the staircase cell}
\label{app:folded}
Define the circular probes centered at $X$ and $Y$ for a diagonal momentum offset $\bk=(\kappa,\kappa)$ as $\psi_s^X=[d_x(X+\bk)+s i d_y(Y+\bk)]/\sqrt2$ and $\psi_s^Y=[d_x(Y+\bk)+s i d_y(X+\bk)]/\sqrt2$, with $s=\pm1$. Under the staircase glide reflection $g(x,y)=(y+1,x)$, the horizontal and vertical bond fields transform as
\begin{equation}
U_g\begin{pmatrix}d_x(X+\bk)\\d_y(Y+\bk)\end{pmatrix}U_g^{-1}
=e^{i\kappa}\begin{pmatrix}0&1\\-1&0\end{pmatrix}
\begin{pmatrix}d_x(X+\bk)\\d_y(Y+\bk)\end{pmatrix},
\end{equation}
so $\psi_s^X$ carries glide eigenvalue $\lambda_s=-s i e^{i\kappa}$ whereas $\psi_s^Y$ carries $\lambda_{-s}$. Shifting by the reciprocal-lattice vector $M=(\pi,\pi)$ therefore reverses the circular eigenvalue label $s\to -s$ without reversing the physical helix winding. Parameterizing a transition's unstaggered $x$-bond matrix elements on the two sublattice sites ($A=0$ and $B=\hat x$) as $a$ and $b$ gives the active probe vertices
\begin{equation}
F_s^X=a-e^{-i\kappa}b,\qquad F_{-s}^Y=a+e^{-i\kappa}b,
\label{eq:foldedvertices}
\end{equation}
while the opposite circular channels vanish identically by glide symmetry. For a smooth columnar envelope, the $x$-bond modulation is proportional to $(-1)^x e^{i\bk\cdot\br}$. Translating from $A$ to $B=\hat x$ thus gives $b\simeq-e^{i\kappa}a$: the two terms add at $X$ and nearly cancel at $Y$. Glide symmetry fixes the channel exchange; the measured slow-weight ratio $Z_Y/Z_X\simeq5\times10^{-4}$ constrains the residual mismatch of the two matrix elements (Sec.~\ref{sec:xy}).

\subsection{Microscopic second-harmonic quadratures}
\label{app:harmonicmatching}
Defining the lattice complex bond operator $\Psi_{\rm mic}=(-1)^xP_x+i(-1)^yP_y$, spin-$1/2$ projector idempotency ($P_\alpha^2=P_\alpha$) yields
\begin{align*}
\tfrac12\{\Psi_{\rm mic}^\dagger,\Psi_{\rm mic}\}&=P_x+P_y,\\
\tfrac12[\Psi_{\rm mic}^2+(\Psi_{\rm mic}^\dagger)^2]&=P_x-P_y,
\end{align*}
matching $u$ to $|\Psi|^2$ and $v$ to $\operatorname{Re}\Psi^2$ near $\Gamma$. Constructing the imaginary part $\Psi_{\rm mic}^2-\text{H.c.}$ requires the anticommutator of two singlet projectors sharing a common lattice site; applying $\{S_i^a,S_i^b\}=\delta_{ab}/2$ gives
\begin{equation}
\{P_{ij},P_{ik}\}=\tfrac12(P_{ij}+P_{ik}-P_{jk}),
\label{eq:app-projector-anticommutator}
\end{equation}
which introduces the diagonal next-nearest-neighbor singlet projector $P_{jk}$ and reduces $\Psi_{\rm mic}^2=N_c+iN_s$ to Eq.~\eqref{eq:harmonic-micro} with independent coarse-graining prefactors.

Along the diagonal cut $\bq=(q,q)$, twofold rotation $U_{\cal I}$ about an $x$-bond center [$(x,y)\mapsto(1-x,-y)$] separates the even cosine and odd sine components (referred to below as quadratures). Projecting onto the $U_{\cal I}$-odd sector isolates
\begin{align}
N_s^{\rm o}(\bq)
&\equiv\tfrac12[N_s(\bq)-U_{\cal I}N_s(-\bq)U_{\cal I}^{-1}]\nonumber\\
&=-\tfrac12e^{-iq/2}\cos(q/2)\,d_d(\bq+M),
\label{eq:oddquadrature}
\end{align}
where $d_d(\bq)$ shares the anchor convention $\br$ of $P_d(\br)$. Evaluating Eq.~\eqref{eq:oddquadrature} on the outer segment $\bq+M$ ($q\to q+\pi$) yields $N_s^{\rm o}(\bq+M)=-\tfrac14(1-e^{-iq})d_d(\bq)$, whose geometric form factor vanishes identically at $M$ ($q=0$). Away from $M$, rotation parity excludes derivative-free mixing with the cosine quadrature. The opposite rotation parities of the two quadratures, together with time reversal, make $G_{co}$ purely imaginary along this cut. Writing $N_c\simeq Z_c\operatorname{Re}\Psi^2$ and $N_s^{\rm o}\simeq Z_o\operatorname{Im}\Psi^2$ with relative amplitude ratio $r=Z_o/Z_c$ yields the amplitude-matched chirality-resolved probes of Eq.~\eqref{eq:harmonic-circular},
\begin{equation}
K_\pm=\frac{N_c\pm iN_s^{\rm o}/r}{\sqrt2}
\simeq\frac{Z_c\rho^2}{\sqrt2}e^{\pm2i\theta},
\label{eq:app-calibrated-probes}
\end{equation}
whose imaginary-time correlators take the form
\begin{equation}
G_{K_\pm}=\tfrac12\left(G_{cc}+G_{oo}/r^2\pm2\operatorname{Im}G_{co}/r\right).
\label{eq:calibratedmatrix}
\end{equation}
Here the off-diagonal cross-correlation $\operatorname{Im}G_{co}$ is essential: in a glide-invariant ensemble, same-momentum nearest-neighbor combinations obey $G_{d_x+id_y}=G_{d_x-id_y}$ identically and cannot separate the conjugate second-harmonic phason branches.

\section{SSE estimators, ensembles, and analytic continuation}
\label{app:methods}

\subsection{Continuous-time scalar-projector estimators}
The momentum-resolved bond-singlet correlator for a fixed bond orientation is
\begin{equation}
G(\bk,\tau)=\frac1N\sum_{b,b'}
e^{i\bk\cdot(\br_b-\br_{b'})}G_{bb'}(\tau),
\label{eq:projector-fourier}
\end{equation}
where $G_{bb'}(\tau)=\langle P_b(\tau)P_{b'}(0)\rangle$, $N=V=L^2$, and $\br_b$ denotes the bond's anchor site. Equation~\eqref{eq:projector-fourier} follows the positive Fourier convention of the simulation code, matching $\langle d_\alpha(-\bk,\tau)d_\alpha(\bk,0)\rangle$ under the negative-exponent convention of Sec.~\ref{sec:model}; for the $p$-channel files used in Fig.~\ref{fig:phasoncuts}, the manuscript coordinate is $n_X=-n_{\rm file}$, as in Fig.~\ref{fig:circular} for $\psi_+$.

For a background operator string in Eq.~\eqref{eq:sse-expansion}, let $n_J$ and $n_Q$ count the single-projector and three-projector Hamiltonian vertices, giving expansion order $n=n_J+n_Q$ and total projector count $N_v=n_J+3n_Q$. Summing over the two Ising spin orientations of each closed loop yields the configuration weight
\begin{equation}
W(\mathcal G)=\frac{\beta^n}{n!}
\left(\prod_{p=1}^n c_{a_p}\right)2^{N_{\rm loops}-N_v},
\label{eq:app-graph-weight}
\end{equation}
where each $Q_3$ interaction acts as a single composite event in imaginary time carrying three simultaneous projector vertices.

Inserting the two measured projectors at separation $\tau$ and expanding both intervening thermal propagators~\cite{Sandvik1992TimeCorr,DorneichTroyer2001} gives
\begin{align}
G_{bb'}(\tau)
&=\frac{1}{Z}\operatorname{Tr}[e^{(\beta-\tau)\mathcal K}P_b e^{\tau\mathcal K}P_{b'}]
\nonumber\\
&=\frac{1}{Z}\sum_{r,s\geq0}\frac{\tau^r(\beta-\tau)^s}{r!s!}
\operatorname{Tr}[\mathcal K^sP_b\mathcal K^rP_{b'}].
\label{eq:projector-time-expansion}
\end{align}
For $n=r+s$ background events, dividing by $\beta^n/n!$ produces the binomial separation weight
\begin{equation}
B_{n,r}(x)=\binom nr x^r(1-x)^{n-r},\qquad x=\tau/\beta,
\label{eq:sse-time-weight}
\end{equation}
which equals the probability that $r$ of the $n$ uniformly distributed event times on $[0,\beta)$ fall between the probes; averaging over periodic time origins yields continuous-time correlators free of Trotter discretization error.

For a nearest-neighbor bond, every nonzero matrix element of $P_b$ in the Marshall basis equals $1/2$, and inserting a single projector either merges two loops or splits one:
\[
\langle P_{ij}\rangle_{\rm graph}=\frac14+\frac34\delta_{\rm same\ loop}.
\]
Inserting both probes jointly at fixed background string and insertion times yields the estimator
\begin{equation}
\mathcal E_{bb'}=\frac{W(\text{graph with two probes})}{W(\text{graph})}
=\frac14\,2^{\Delta N_{\rm loops}},
\label{eq:sse-insertion-weight}
\end{equation}
taking values $1/16$, $1/4$, or $1$, where $\Delta N_{\rm loops}$ is the combined change in loop count. Evaluating joint loop connectivity preserves the connected off-diagonal response without dividing by any bond coupling, keeping the estimator well defined even at $h=1$ where weak bonds vanish. For the diagonal next-nearest-neighbor singlet projector $P_d$ in Eq.~\eqref{eq:harmonic-micro}, connecting sites on the same sublattice introduces relative Marshall signs absent for nearest-neighbor bonds; we evaluate $P_d$ using a signed graph estimator without modifying the sampled Hamiltonian. Both the nearest-neighbor and diagonal-bond estimators agree with finite-temperature exact diagonalization of the staircase $J$--$Q_3$ Hamiltonian on a $4\times4$ periodic square lattice across the columnar VBS, HVB, and N\'eel regimes.

\begin{figure*}[t!]
\includegraphics[width=\textwidth]{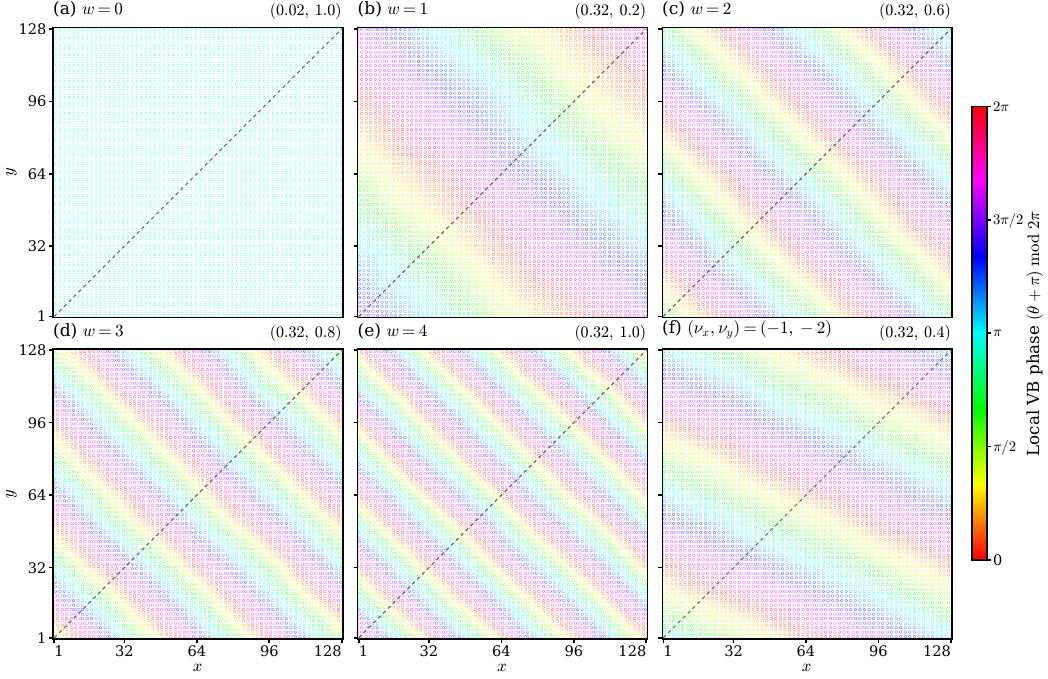}
\caption{Discrete real-space VB textures at $L=\beta=128$ for the indicated $(g,h)$ values. (a--e) Diagonal sectors $(\nu_x,\nu_y)=(-w,-w)$ for $w=0,1,2,3,4$, with (a) showing the unwound columnar reference. (f) Non-diagonal $(-1,-2)$ texture at $h=0.4$. Ellipses represent measured nearest-neighbor scalar bonds colored by local VB phase (palette of Fig.~\ref{fig:model}(d)) with opacity proportional to bond strength on a common scale. Dashed lines indicate diagonal circulation cuts ($\nu_{\rm diag}=-2w$ in (a--e) and $-3$ in (f)).}
\label{fig:realspacewindings}
\end{figure*}

\subsection{Ensembles and topological sector sampling}
Unless otherwise specified, spectra are evaluated at $L=\beta=128$ using $128$ independent Markov chains per parameter point. Following thermal annealing and equilibration, each chain runs for roughly $2\times10^5$ Monte Carlo sweeps, recording measurements every ten sweeps. We check stationarity within each chain by comparing averages from the first and second halves of the run.

Because changing the spatial winding requires a macroscopic phase slip, independent chains can remain trapped in distinct topological sectors, so stationary correlators do not imply inter-sector equilibration; the sampled sectors are instead tracked directly in real space as described below. Three data sets differ from this default protocol: the finite-size scaling series of Fig.~\ref{fig:phasonfss} uses fewer independent Markov chains per system size; the paired DD--PP and spin comparisons of Sec.~\ref{sec:channels} are measured on common $L=\beta=96$ configurations; and the second-harmonic correlation matrix comes from a dedicated six-operator ensemble described in Appendix~\ref{app:harmonicdata}. Static susceptibilities in Fig.~\ref{fig:windingchi}(b,d) integrate the measured correlators over $[0,\beta]$, with $\bar\chi$ averaging $d_x$ near $X$ and $d_y$ near $Y$ at equal residual momentum and the disconnected product of one-point means subtracted at $\Gamma$ in the displayed $v$ cut. All other displayed momenta have vanishing one-point means by translation symmetry on the finite torus.

\subsection{Real-space winding extraction}
\label{app:realspacepatterns}
The winding sectors in Fig.~\ref{fig:windingchi}(a,c) are measured from independent static runs via the local $\mathrm{SU}(2)$-scalar bond field~\cite{Zhao2020HVB}
\begin{equation*}
T_x^P(\br)=\frac{(-1)^x}{6}\sum_{j=-1}^{1}
\left[\bar P_x(\br+j\hat y)-\bar P_x(\br-\hat x+j\hat y)\right],
\end{equation*}
with $T_y^P$ obtained by exchanging $x$ and $y$, and $\Psi_{\rm loc}=T_x^P+iT_y^P$. Here $\bar P_{x,y}(\br)$ are bond averages accumulated over short Monte Carlo windows chosen brief enough to precede slow helix diffusion, yielding finite-window bond textures rather than instantaneous dimer coverings or symmetry-restored full-ensemble averages.

After Gaussian smoothing over one lattice spacing, we evaluate the phase circulations $\nu_x$, $\nu_y$, and $\nu_{\rm diag}$ of $\Psi_{\rm loc}$ around all closed axial and diagonal loops. A window is assigned to a sector when parallel loops yield consistent integers satisfying $\nu_{\rm diag}=\nu_x+\nu_y$ without amplitude nodes, and a chain is assigned when its windows agree (robust to smoothing width and window length). Across the helical phase, nearly all chains yield a single consistent winding number. At $h=0.4$, however, diagonal and non-diagonal windings coexist across chains, whereas on the N\'eel side no coherent winding is resolved. Chain counts per sector reflect initialization and trapping rather than equilibrium weights. Vertical phase guides in Fig.~\ref{fig:windingchi}(a,c) mark $g_c\simeq0.046$~\cite{LiuLouChen2026tilted}, $g_c\simeq0.342$~\cite{Zhao2020HVB}, and a schematic boundary at $h=0.15$.

Figure~\ref{fig:realspacewindings} displays raw single-chain textures without Fourier filtering or phase alignment: in diagonal sectors the phase winds by $-2\pi w$ around each lattice axis and $-4\pi w$ along the diagonal, whereas in panel (f) unequal axial windings $(-2\pi,-4\pi)$ produce oblique phase fronts with diagonal circulation $-6\pi$ inside one coherent chain.

\subsection{Analytic continuation and spectral display}
\begin{figure*}[t!]
\includegraphics[width=\textwidth]{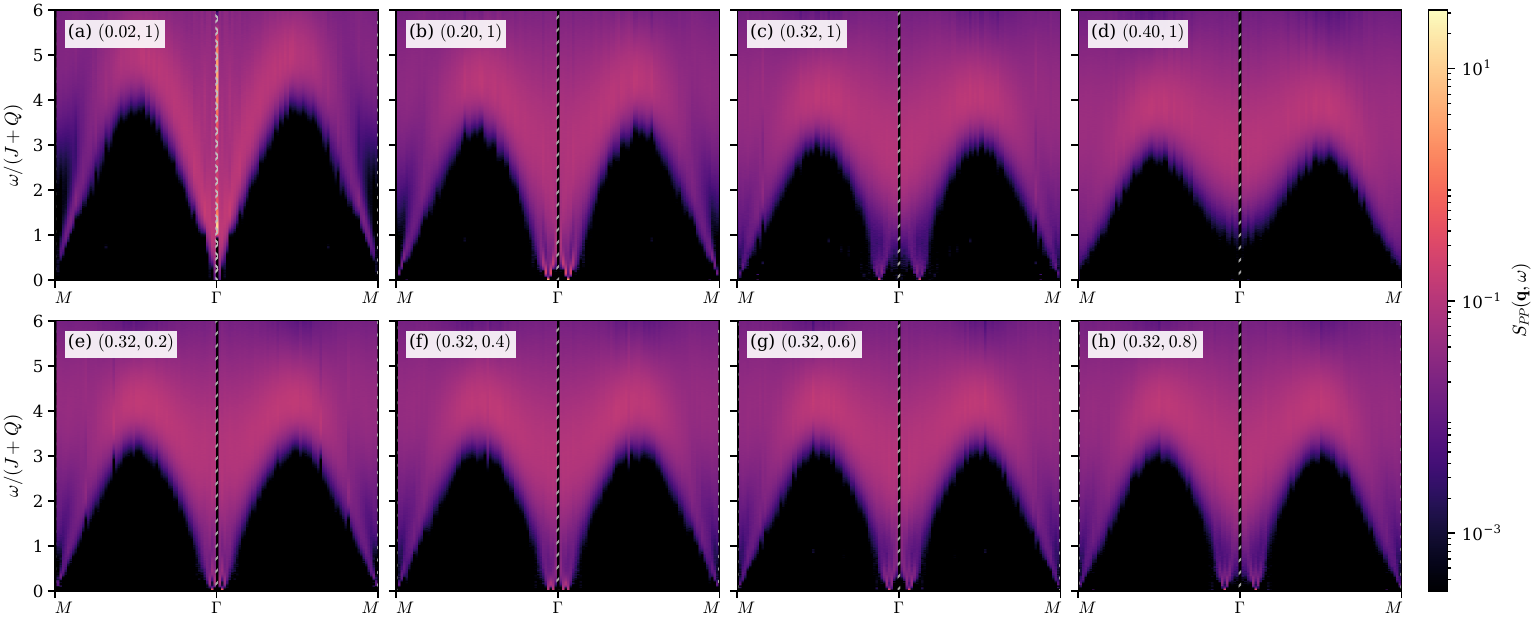}
\caption{Real scalar bond $d_x$ along $M$--$\Gamma$--$M$ across the parameter grid of Fig.~\ref{fig:gmscan}, sharing the same absolute normalization and display conventions.}
\label{fig:gmscanx}
\end{figure*}
\begin{figure*}[t!]
\includegraphics[width=\textwidth]{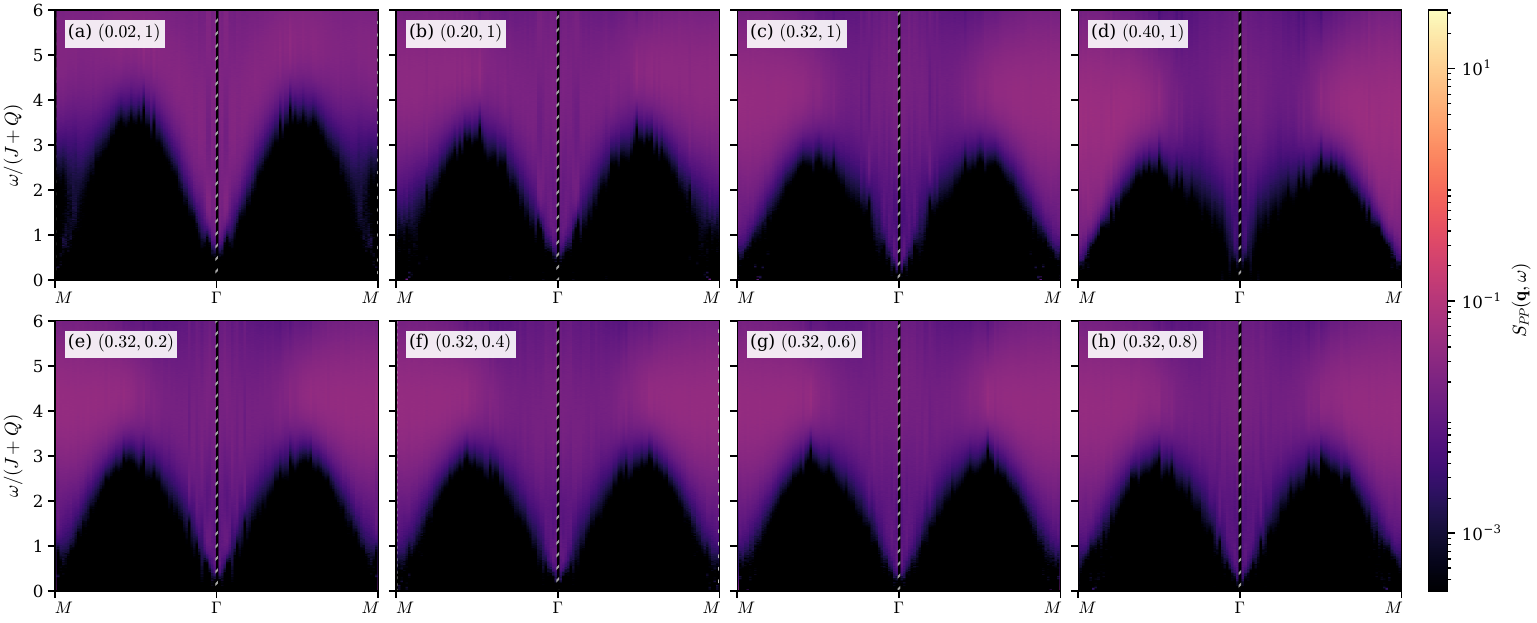}
\caption{Symmetric scalar bond $u$ along the same diagonal cuts. Hatched columns indicate omitted or poorly fitted continuations; black pixels lie below the intensity threshold.}
\label{fig:gmscanu}
\end{figure*}
Before continuation, correlators and their chain-level covariance matrices are constructed retaining imaginary times with relative statistical error below $10\%$. Spectra are reconstructed via SAC using equal-weight $\delta$ functions with simulated-annealing sampling temperatures~\cite{ShaoSandvik2023}. Alternative SAC parameterizations can be compared systematically by cross validation~\cite{Schumm2024CrossValidation}; for representative momenta near the shifted wave vectors $\bq_c$, we checked that varying the entropic weight or random seed does not change the spectral features discussed in the main text.

All spectral plots follow the DSF normalization $S_O(\bq,\omega)$ of Eq.~\eqref{eq:DSF}, related to the internal SAC histogram $A_O(\bq,\omega)$ by
\begin{equation}
A_O(\bq,\omega)=\pi S_O(\bq,\omega),\qquad \omega>0,
\label{eq:internal-sac-normalization}
\end{equation}
so histogram intensities and thresholds are divided by $\pi$. For a Hermitian probe, $\chi''(\omega)=\pi(1-e^{-\beta\omega})S(\omega)$, and the isothermal susceptibility in Eq.~\eqref{eq:static-chi} includes any zero-frequency weight of the connected correlator. The disconnected elastic weight $|\langle O_{\bq}\rangle|^2$ would instead add $\beta|\langle O_{\bq}\rangle|^2$ to the time integral of the full correlator.

In all spectral maps we follow three conventions: (i) momentum columns right at $\bq_c$ retain their quasielastic rotor weight and are therefore not used to extract gaps or intrinsic linewidths; (ii) at $\Gamma$ and $M$, disconnected contributions are subtracted, and columns with negligible signal or poor fits (such as $\Gamma$ in $u$, where the disconnected term dominates) are hatched, whereas black pixels fall below the intensity threshold; and (iii) every real-bond spectrum along the diagonal path is continued directly from its own correlator rather than assembled from $u$ and $v$, while circular spectra include measured complex cross-correlations. For rapidly decaying channels restricted to short imaginary times, the visible low-energy onset reflects time-window resolution rather than an excitation gap.

In Fig.~\ref{fig:ddpp}, $G_{QQ}$ is constructed per configuration from paired $D_b$ and $P_b/9$ measurements and continued directly. Because $S_{PP}$, $S_{DD}$, and $S_{QQ}$ are continued with independent regularizations, they satisfy Eq.~\eqref{eq:decomp} to within a few percent of the integrated weight at the three momenta near the fundamental and second-harmonic wave vectors and within $\sim20\%$ at the $\Gamma$--$M$ midpoint, where fast decay restricts the signal to short times.

\subsection{Six-operator second-harmonic measurement and normalization}
\label{app:harmonicdata}
Evaluating the second-harmonic probes $K_\pm$ of Eqs.~\eqref{eq:oddquadrature}--\eqref{eq:calibratedmatrix} requires recording the shared-configuration $6\times 6$ correlation matrix of $d_x$, $d_y$, and $d_d$ at both $\bq$ and $\bq+M$ for $0\le q\le\pi/2$. Within a fixed winding sector, time reversal and twofold rotation enforce $G_{K_+}(-\bq)=G_{K_-}(\bq)$. On the outer segment, $N_c(\bq+M)=d_x(\bq+M)-d_y(\bq+M)$ pairs with the shifted odd quadrature $N_s^{\rm o}(\bq+M)$ derived in Appendix~\ref{app:harmonicmatching}, whose geometric form factor vanishes at $M$.

The amplitude ratio $r=Z_o/Z_c$ between $N_c$ and $N_s^{\rm o}$ is fixed once from the correlator ratio at the second-harmonic wave vector $q_{c,x}=q_{c,y}=\pm\pi/8$,
\begin{equation}
r^2=\frac{\sum_{\tau\in[4,8]}G_{oo}(q_c,\tau)}{\sum_{\tau\in[4,8]}G_{cc}(q_c,\tau)},
\qquad r=0.14469(6),
\end{equation}
and held fixed across the entire cut. At $|q_c|=\pi/8$, the two quadratures achieve coherence $0.9999(3)$, suppressing the intensity ratio between the suppressed and selected channels of $K_\pm$ to $-0.0002(3)$ at $\tau=8$. The glide selection rules also hold within error bars along the cut. Specifically, on the outer segment, the slow tail at the zone-folded image of the second-harmonic wave vector lies below $2\times10^{-4}$ of the primary peak at $|q_c|=\pi/8$, while at the smallest nonzero offset ($j=1$) from $M$ the neutral correlator decays at energy $E_1=0.178(6)$ (compared with $0.171$ obtained from the same velocity $c_\parallel$), with a residue growing linearly over the first three momentum offsets ($j=1,2,3$). Near $M$, $N_s^{\rm o}$ contributes only a few percent of the weight, so $K_\pm$ nearly coincide in the spectra while retaining partial coherence ($0.3$--$0.5$) in imaginary time.

\section{Imaginary-time fitting protocols and effective scales}
\label{app:fits}

\subsection{Rotor fits at the shifted wave vectors and cross-charge consistency}
Right at a shifted wave vector $\bq_c$ with $\ell\ne0$, the residual propagating momentum vanishes and the imaginary-time decay is governed by the compact rotor correlator $C_\ell(\tau)$ of Eqs.~\eqref{eq:rotor} and~\eqref{eq:poisson}. To separate the asymptotic rotor mode from short-time continuum and amplitude contributions, we fit the measured correlator at $\bq_c$ to
\begin{equation}
G(\tau)=A C_\ell(\tau;\Itot)+\sum_r F_r
\frac{e^{-E_r\tau}+e^{-E_r(\beta-\tau)}}{1+e^{-\beta E_r}},
\label{eq:rotorfit}
\end{equation}
where $F=\sum_r F_r$ absorbs faster excitations and $A/(A+F)$ defines the equal-time rotor fraction. In Fig.~\ref{fig:rotorcheck}(a), fitting $\Itot$ and $A/(A+F)$ at $\beta=L$ and varying temperature reproduces the compact curve across sizes with $\Itot\propto V$, while clearly diverging at low temperature from the $n=0$ Gaussian truncation of Eq.~\eqref{eq:poisson}.

For the cross-charge consistency test in Fig.~\ref{fig:rotorcheck}(b--d), charge-one correlators are taken at the fundamental minimum selected by $\psi_+$ and charge-two correlators at the second-harmonic wave vector of $v$ from independent ensembles. Fitting Eq.~\eqref{eq:rotorfit} with one faster exponential term under nonnegative weights, the full imaginary-time covariance matrix, and fit window $\tau\ge4$, we extract $\Itot$ from the fundamental ($\ell=1$) channel and hold it fixed in $C_2(\tau)$. Because the faster term is only weakly constrained, $A/(A+F)$ carries larger uncertainty than $\Itot$. Shifting the lower window cutoff to $\tau=8$ alters the fitted inertias at $g=0.25$ by less than $1\%$ and preserves the fixed-inertia agreement in the charge-two channel, showing that the cross-charge agreement is insensitive to the choice of fit window.

\subsection{\texorpdfstring{Finite-momentum dispersion fits and band edge of $u$}{Finite-momentum dispersion fits and band edge of u}}
In Fig.~\ref{fig:phasonfss}(b), the peak energy $E_1$ at the smallest nonzero momentum offset ($j=1$) of each circular spectrum is averaged over both circular channels and fitted to $E_1=a/L$ for each $\beta/L$ aspect ratio; the bound $\Delta\lesssim0.07$ on any residual pinning gap comes instead from the unconstrained imaginary-time dispersion fit Eq.~\eqref{eq:shell-velocity-fit} in Sec.~\ref{sec:xy}.

Because visible spectral contours depend on probe matrix elements and intensity thresholds, the guide in Fig.~\ref{fig:mgm}(a) tracks the cumulative frequency below which $2\%$ of the $u$ weight ($\omega\le8$) accumulates. Fitting Eq.~\eqref{eq:amplitude} yields $\Delta_b=1.04$ and $A_b=2.99$. Higher cumulative fractions shift the edge smoothly into the band ($\Delta_b\simeq1.5$ at $5\%$ and $2.1$ at $10\%$), while weak low-energy tails pull the $2\%$ contour below the fitted curve near $\Gamma$. The resulting intercept is reproduced across independent ensembles and characterizes a broad band scale $\Delta_b\approx1\text{--}2$ rather than a sharp quasiparticle gap. Table~\ref{tab:parameters} collects these effective scales at the reference point.

\begin{table}[t]
\caption{Effective low-energy and spectral scales at $g=0.32,h=1$, obtained from imaginary-time and continued-spectrum fits.}
\label{tab:parameters}
\begin{ruledtabular}
\begin{tabular}{lll}
Quantity & Value & Origin\\
\hline
$\chi_\phi=\Itot/V$ & $0.006$--$0.008$ & rotor fits at $\bq_c$\\
$c_\parallel$ & $2.461(30)$ & imaginary-time dispersion fit\\
phason gap $\Delta$ & $\lesssim0.07$ & imaginary-time dispersion fit\\
$\sqrt2c_\parallel$ & $3.48$ & top of the periodic phase band\\
$\Delta_s$; $2\Delta_s$ & $0.22$; $0.44$ & spin gap; pair threshold\\
$\Delta_b$, $A_b$ & $1.04$, $2.99$ & $2\%$ edge of the $u$ band\\
\end{tabular}
\end{ruledtabular}
\end{table}

\bibliography{refs}
\end{document}